\documentclass[prd,aps,preprint,preprintnumbers,nofootinbib]{revtex4}
\usepackage{epsfig,footnote}
\usepackage{ulem}
\usepackage{color}
\usepackage{array}
\usepackage{amssymb}
\usepackage{amsmath}
\usepackage{graphicx,subfigure}
\usepackage{longtable}
\usepackage{verbatim}
\usepackage{amsfonts}
\usepackage{hyperref}
\usepackage{cancel}

\begin{document}
\title{{\it CP} asymmetry in three-body hadronic $D$-meson decays}
\author{Peng-Bo Li$^{1}$ and Si-Hong Zhou$^{1,2}$\footnote{corresponding author: shzhou@imu.edu.cn}}

\affiliation{$^{1}$Inner Mongolia Key Laboratory of Microscale Physics and Atom Manufacturing, 
School of Physical Science and Technology, 
Inner Mongolia University, Hohhot 010021, China\\
$^{2}$Center for Quantum Physics and Technologies, 
Inner Mongolia University, Hohhot 010021, China}
\date{\today}

\begin{abstract}
We present a systematic analysis of {\it CP} asymmetries 
in the three-body decays $D \to P_1 (V \to)  P_2 P_3 $
within the factorization-assisted topological-amplitude (FAT) 
framework, where $D$ denotes $D^0$, $D^+$, and $ D^+_s$ 
mesons, $V$ stands for the vector resonances 
$\rho, K^*, \omega$, and $\phi$, and $P_{1,2,3}$ are 
the light pseudoscalar mesons $\pi,K$, and $\eta^{(\prime)}$.
The FAT approach ensures a consistent treatment of the tree and penguin 
topologies, where the nonfactorizable contributions at the loop level are 
related to those at the tree level through operator relations.
The tree-level nonfactorizable parameters are extracted from
the measured branching fractions, so that the 
strong phases generated by final-state interactions
and resonance effects are automatically included.
Incorporating these phases and determining them
accurately are both essential for 
predicting the {\it CP} asymmetries generated by 
interference among tree amplitudes 
and between the tree and penguin amplitudes.
The integrated {\it CP} asymmetries with a single resonance
can reach to the order of $10^{-4}-10^{-3}$, within the reach of LHCb, Belle II and STCF.
For several resonances of comparable mass overlap,
the interference enhances the local {\it CP} asymmetries on the Dalitz plot to
$10^{-3}$ even though the integrated values are as small as $10^{-5}$ or
$10^{-6}$, as in the $D^0\to\pi^+\pi^-\pi^0$ and $D^0\to K^+K^-\pi^0$ modes,
so that two-dimensional Dalitz analyses offer a sensitivity superior to that
of integrated measurements.

\end{abstract}

\maketitle

\section{Introduction}\label{Introduction}
The first evidence of {\it CP} violation in the charm sector was
reported by the LHCb Collaboration using 0.62 $\mathrm{fb}^{-1}$ 
of 2011 data~\cite{LHCb:2011osy}, which revealed a nonzero 
difference in time-integrated {\it CP} asymmetries:
$\Delta A_{CP} \equiv A_{CP}(K^+ K^-)- A_{CP}(\pi^+ \pi^-)=
 (0.82\pm0.21\pm 0.11)\%$. This discovery has motivated 
 extensive theoretical research on {\it CP} asymmetry in the 
 charm sector~\cite{Li:2012cfa, Qin:2013tje,Cheng:2012wr,
 Brod:2011re,Pirtskhalava:2011va,Brod:2012ud,Hiller:2012xm,
 Franco:2012ck,Feldmann:2012js,Muller:2015rna,Khodjamirian:2017zdu} 
 with predicted asymmetries typically spanning the range of 
 $10^{-4}$ to $10^{-2}$. The first observation of {\it CP} violation 
 in charm decays by the LHCb collaboration in 2019, $\Delta A_{CP}
 \equiv  A_{CP}(K^+ K^-)- A_{CP}(\pi^+ \pi^-)= (-1.54 \pm0.29) 
 \times 10^{-3}$, with a significance of 
 $5.3 \sigma$~\cite{LHCb:2019hro}, has raised a critical question:
 is this effect consistent with the Standard Model (SM)?
Naively, the interference between the penguin ($P$) and the tree 
($T$) amplitudes in $D \to K^+K^-$ and $D \to  \pi^+\pi^-$ decays
is expected to be of order 
$|P/T|\sim \alpha_s(\mu_c)/\pi \sim \mathcal{O}(0.1)$.
Combined with CKM suppression, this yields SM {\it CP} asymmetries 
of order $\mathcal{O}(10^{-4})$, which appear insufficient to account 
for the LHCb measurement at the $\mathcal{O}(10^{-3})$ level.
Consequently, reliably calculating the tree and penguin contributions 
within the SM is essential for understanding the observed {\it CP} violation 
in charm decays.

In the charm sector, QCD-inspired factorization approaches to the 
dynamics of charm weak decays, such as QCDF~\cite{Beneke:2000ry}, 
PQCD~\cite{Lu:2000em,Keum:2000wi}, and SCET~\cite{Bauer:2001yt}, 
are not reliably applicable, since $m_c \sim \mathcal{O}(1\mathrm{GeV})$ 
is not sufficiently heavy and the $\mathcal{O}(1/m_c)$ expansion does 
not converge well. Conventional systematic analyses of charm decays 
are primarily based on flavor SU(3) symmetry, including topological 
diagram approach~\cite{Cheng:1982hq,Datta:1984jx}.
Within this framework, tree amplitude parameters can be precisely 
extracted from the abundant experimental data on branching fractions, 
allowing for reliable estimates of {\it CP} asymmetries induced by 
interference among tree amplitudes. In contrast, penguin amplitudes
remain poorly constrained, as branching fractions are largely insensitive 
to them. This makes predictions for {\it CP} asymmetries arising from 
tree and penguin interference highly uncertain.

In topological diagram analyses of $D \to PP, PV$ decays~\cite{Cheng:2012wr,
Cheng:2012xb,Cheng:2019ggx,Cheng:2021yrn}, next-to-leading-order (NLO) 
predictions of QCDF are used to give a crude estimate of the short-distance
penguin contributions, yielding QCD penguin-induced {\it CP} asymmetries
of order $(1\sim 2) \times 10^{-4}$, or even smaller. Such suppressed values 
indicate that nonfactorizable QCD penguin contributions must be significant 
for explaining the measured direct {\it CP} asymmetry difference 
$\Delta A^\mathrm{dir}_{CP}= -(0.645\pm0.180)\%$ in $D^0 \to K^+ K^-$ 
and $D^0 \to \pi^+ \pi^-$ decays.
In order to incorporate the nonfactorizable QCD penguin contributions 
more comprehensively, the factorization-assisted topological-amplitude 
(FAT) approach was first proposed for analyses of $ D \to PP$ 
decays~\cite{Li:2012cfa}, and later extended to $D \to PV$ 
decays~\cite{Qin:2013tje}. This approach is built upon the topological 
diagram framework~\cite{Cheng:2010ry,Cheng:2012wr}, in which decay 
amplitudes are classified into distinct topological amplitudes according to 
the topologies of the weak interactions. However, unlike in the 
conventional topological diagram approach, the topological amplitudes 
for different decay modes are no longer treated directly as universal 
parameters based on flavor SU(3) symmetry. Instead, they are first 
factorized into Wilson coefficients and long-distance hadronic matrix 
elements. The hadronic matrix elements are then further factorized 
into form factors, decay constants, and meson masses, assisted by 
QCD factorization, in order to account for SU(3) symmetry breaking 
effects. The remaining nonfactorizable parts are then allowed to be 
characterized by a minimal set of universal parameters for different 
decay modes, which can be extracted from a global fit to experimental 
data. This is the key feature of the FAT approach in treating penguin 
amplitudes of charm decays. More specifically, since the four-quark 
operators contributing to the penguin amplitudes share similar forms 
as those in tree amplitudes, or can be related to them, the 
nonfactorizable contributions to the penguin amplitudes can be taken 
to be identical to those in the tree amplitudes. In this way, both tree 
and penguin amplitudes can be treated within a unified framework. 
This consistent treatment of tree and penguin amplitudes makes 
precise predictions for {\it CP} asymmetry become possible. 
Furthermore, in the FAT framework, all nonfactorizable contributions 
to the penguin amplitudes are fully absorbed into a set of nonfactorizable 
parameters. Beyond the leading-power vertex corrections and hard 
spectator interactions considered in QCDF, these parameters also 
encode subleading power corrections, such as final-state interaction 
(FSI) effects from inelastic rescattering and resonance effects.
This would enable the penguin amplitudes to interfere with the tree 
amplitudes sufficiently strongly, so that the resulting {\it CP} asymmetries 
could reach $\mathcal{O}(10^{-3})$. For instance, the FAT prediction of 
$\Delta A_{CP}=(-0.57 \sim -1.87) \times 10^{-3}$ obtained 
in 2012~\cite{Li:2012cfa} agrees well with the first observation of 
{\it CP} violation in charm decays by LHCb,
$\Delta A_{CP} \equiv A_{CP}(K^+ K^-)- A_{CP}(\pi^+ \pi^-)=
 (-1.54 \pm0.29) \times 10^{-3}$. Further applications of the FAT 
 approach can be found in Refs.~\cite{ Zhou:2015jba, Zhou:2016jkv, 
 Wang:2017hxe,Qin:2021tve,Jiang:2017zwr,Wang:2017ksn,
 Yu:2017oky,Zhou:2019crd,Zheng:2025ryf,Ou-Yang:2026fyc} 
for two-body decays of $D$ and $B$ mesons, and Refs.
\cite{Zhou:2021yys,Zhou:2023lbc,Zhou:2024qmm,Ou-Yang:2025ije,
Zhou:2025nao,Wang:2025rkr} for quasi-two-body $B$ and $D$ decays.

In this work, we apply the FAT approach to systematically study
{\it CP} asymmetries in three-body decays $D \to  P_1(V \to) P_2 P_3$ 
 ($D=D^0,\, D^+, \, D^+_s$, $V=\rho$, $K^*$, $\omega$, $\phi$, 
 and $P_{1,2,3}=\pi$, $K$, $\eta^{(\prime)}$). We first briefly 
 recapitulate the {\it CP} asymmetries in two-body $D \to  PV$ 
 decays, which were previously predicted within the FAT 
 framework in Ref.~\cite{Qin:2013tje} and recently updated 
 in Ref.~\cite{Zheng:2025ryf}. In particular, we explain 
why the {\it CP} asymmetries of $D^0 \to \pi^+ \rho^-$ 
and $D^0 \to K^+ K^{*-}$ are suppressed to the order of 
$10^{-5}$, far below those in $D \to  PP$ decays, and 
discuss the origin of discrepancy between the QCDF 
and FAT predictions for these two modes. We then 
extend our analysis to three-body decays 
$D\to  P_1(V \to) P_2 P_3$, where each mode is 
mediated by a single intermediate vector resonance $V$. 
In experimental analysis, the fit fractions of individual 
resonant and nonresonant components for multibody 
decays can be measured through amplitude analysis 
using the Dalitz-plot technique, in which the resonances 
are parametrized by relativistic Breit-Wigner (RBW) line 
shapes and nonresonant contributions by exponential 
distributions. Our theoretical predictions can be directly 
tested against such experimental analyses.
Furthermore, we investigate the Dalitz plot distributions 
of {\it CP} asymmetries, particularly for modes involving 
multiple vector resonances with similar masses. 
The interference among these resonances, especially 
in overlapping invariant-mass regions, can give rise to 
sizable local {\it CP} asymmetries. 
Experimental efforts to measure {\it CP} asymmetries 
in three-body $D$ decays via Dalitz-plot analysis are 
currently ongoing~\cite{LHCb:2011nqf,BaBar:2012ize}.
From a theoretical perspective, such analyses have 
been performed within the topological diagram 
\cite{Cheng:2021yrn}, and QCDF approach~\cite{Boito:2017jav} 
frameworks. The FAT approach was previously applied to to 
specific three-body modes, including $D^0 \to K^+ K^- \pi^0$ 
~\cite{Zhou:2018suj} and 
$D^\pm \to K^{*}(890)^0 \pi^\pm+\bar K^{*}(890)^0 \pi^\pm 
\to K_{S,L}^0  \pi^0 \pi^\pm$ ~\cite{Wang:2022hop},
based on previous results of Ref.~\cite{Qin:2013tje}.
Recently, we have updated the nonfactorizable parameters 
in the topological amplitudes by fitting the latest data on 
$D \to PV$ decays~\cite{Zheng:2025ryf}.
Following our successful predictions for the branching 
fractions of $D\to  P_1(V \to) P_2 P_3$ decays using 
these updated parameters~\cite{Zhou:2025nao},  
we now proceed to calculate their {\it CP} asymmetries. 

 The remainder of this paper is organized as follows. 
 In Sec.~\ref{sec:2}, we introduce the theoretical framework. 
Numerical results and detailed discussions are presented in Sec.~\ref{sec:3},
and conclusions are summarized in Sec.~\ref{sec:4}.
 

\section{Factorization Amplitudes for Topological Diagrams}\label{sec:2}
We apply the FAT approach to the amplitude analysis of  
$D  \to  P_1 (V\to) P_2 P_3$ decays. 
The quasi-two-body process, $D \to  P_1 (V\to ) P_2 P_3$ 
proceeds through two sequential stages: the weak decay 
$D  \to  P_1 V$, followed by the strong decay $V \to P_2 P_3$. 

\begin{figure} [htb]
\begin{center}
\vspace{-1cm}
\scalebox{1}{\epsfig{file=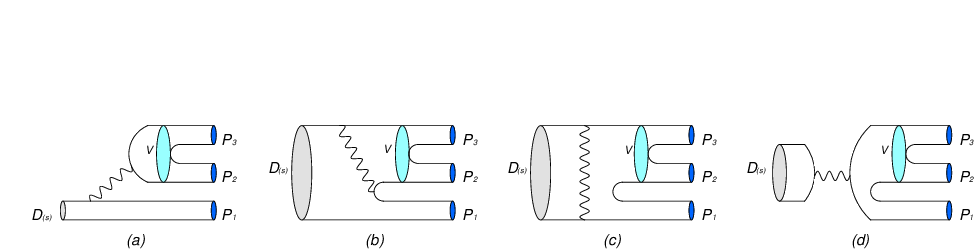}}
\caption{Topological tree diagrams for $D \to P_1(V\to ) P_2 P_3 $ with the wave line representing a W boson: 
(a) the color-favored tree emission diagram T, 
(b) the color-suppressed tree emission diagram C, 
(c) the W-exchange tree diagram E, 
and (d) W-annihilation tree diagram A.}
\label{tree}
\end{center}
\end{figure}

\begin{figure} [htb]
 \begin{center}
  \vspace{-2cm}
 \scalebox{1}{\epsfig{file=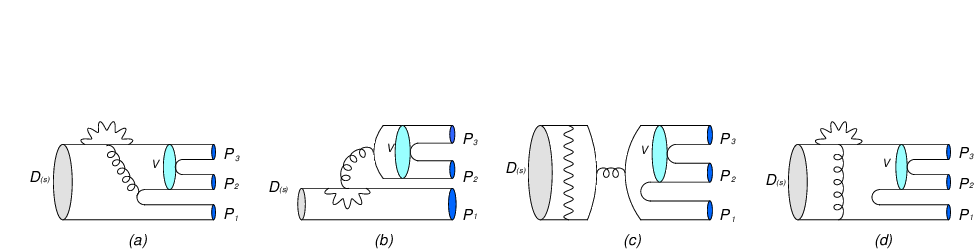}}
 \caption{Topological penguin diagrams for $D \to P_1(V\to ) P_2 P_3 $ 
 decay with a wavy line representing the $W$ boson and 
a curly line the gluon:
   (a) color-favored penguin diagram $PT$,
   (b) color-suppressed penguin diagram $PC$, 
   (c) $W$-exchange penguin diagram $PE$,
   and (d) $W$-annihilation penguin diagram $PA$.}
  \label{penguin}
  \vspace{-0.7cm}
 \end{center}
  \end{figure}

In the first step of the FAT approach, the topological diagrams 
for $D  \to  P_1 (V\to ) P_2 P_3$ are classified according 
to their weak interaction: at leading order by quark-level transition 
$c \rightarrow \,d(s)\, u \, \bar{d} (\bar s)$,
and at next-to-leading order by $c \rightarrow \,u\, \, q\, \bar{q} $ 
with $q=u, d, s$. The resulting topological diagrams,
as shown in Figs.\ref{tree} and \ref{penguin}, fall into four types:
(a) color-favored tree emission diagram $T$, 
(b) color-suppressed tree emission diagram $C$,  
(c) $W$-exchange tree diagram $E$, and 
(d) $W$-annihilation tree diagram $A$.
The corresponding penguin diagrams are obtained by
replacing ``tree" with ``penguin", and are denoted by 
$PT$, $PC$, $PE$ and $PA$. In these figures, we 
only show the case in which the intermediate 
resonance (green ovals) is the emitted  particle 
in emission diagrams; the recoiling particle scenario
is omitted.
  
The second step of the FAT approach is the key step that
distinguishes it from the conventional topological diagram method,
in which the topological amplitudes are treated directly as free parameters.
Here, we calculate these topological amplitudes assisted by QCD factorization.
The tree amplitudes have been studied in the analysis of 
branching fractions of $D \to  P_1 (V\to ) P_2 P_3$ decays
in Ref.~\cite{Zhou:2025nao}.
We therefore adopt  them here for the analyses 
of {\it CP} asymmetries and focus on the calculation of penguin 
amplitudes, which were neglected in the branching fraction calculation.
The four tree topological diagrams shown in Fig.~\ref{tree} are listed
 below
\begin{align}\label{eq:T}
\begin{aligned}
T_{(P_2 P_3)P_1}
&=2\, \mathbf{p_1} \cdot \mathbf{p_2}\, \sqrt 2 G_{F} V_{cq}^*V_{uq^{'}}\, \, 
a_1({\mu})\, f_{P_1}\, m_{V} A_0^{D V} (m_{P_1}^2)\, \frac{g_{ V P_2 P_3}} {s-m_{V}^{2}+i m_{V} \Gamma_{V}(s)} \, ,\\
T_{P_1(P_2 P_3)}
&=2 \, \mathbf{p_1} \cdot \mathbf{p_2}\,  \sqrt 2 G_{F} V_{cq}^*V_{uq^{'}}\,  \, 
a_1({\mu})\, f_{V} m_{V} F_1^{D P_1} (s)\,  \frac{g_{ V P_2 P_3}} {s-m_{V}^{2}+i m_{V} \Gamma_{V}(s)} \, ,
\end{aligned}
\end{align}
\begin{align}\label{eq:C}
\begin{aligned}
C_{(P_2 P_3) P_1}&=2\, \mathbf{p_1} \cdot \mathbf{p_2}\, \sqrt 2 G_{F} V_{cq}^*V_{uq^{'}}\,  
a_2^P(\mu)\,
f_{P_1}\, m_{V} A_0^{DV} (m_{P_1}^2)\, \frac{g_{ V P_2 P_3}} {s-m_{V}^{2}+i m_{V} \Gamma_{V}(s)} \, ,\\
C_{P_1 (P_2 P_3) }
&=2\, \mathbf{p_1} \cdot \mathbf{p_2}\,  \sqrt 2 G_{F} V_{cq}^*V_{uq^{'}}\,  a_2^V(\mu)\, 
  f_{V} m_{V} F_1^{D P_1} (s)\,\frac{g_{ V  P_2 P_3}} {s-m_{V}^{2}+i m_{V} \Gamma_{V}(s)} \, ,
\end{aligned}
\end{align}
\begin{align}\label{eq:E}
E_{P_1 P_2 P_3}
&=2\, \mathbf{p_1} \cdot \mathbf{p_2}\,  \sqrt 2 G_{F} V_{cq}^*V_{uq^{'}}\, C_2(\mu)\, 
\chi^E_{q(s)}\, \mathrm{e}^{i\phi^E_{q(s)} } \, 
f_{D} m_{V} \frac{f_{V} f_{P_1}}{f_{\pi} \, f_\rho}\, \frac{g_{V  P_2 P_3}} {s-m_{V}^{2}+i m_{V} \Gamma_{V}(s)} \, ,\\
A_{P_1 P_2 P_3}
\label{eq:A}
&=2\, \mathbf{p_1} \cdot \mathbf{p_2}\,  \sqrt 2 G_{F} V_{cq}^*V_{uq^{'}}\, 
C_1(\mu)\, \chi^A_{q(s)}\, \mathrm{e}^{i\phi^A_{q(s)} }
f_{D} m_{V} \frac{f_{V} f_{P_1}}{f_{\pi} \, f_\rho}\, \frac{g_{V  P_2 P_3}} {s-m_{V}^{2}+i m_{V} \Gamma_{V}(s)} \, ,
\end{align}
with the effective coefficients
\begin{align}\label{a1a2}
\begin{aligned}
a_1(\mu)&=C_2(\mu)\, +\, C_1(\mu)\left( \frac{1}{N_C}\, +\, \chi^T\right),\\
a_2^{V(P)}(\mu)&=C_1(\mu)\, +\, C_2(\mu)
\left({1\over N_C}\, +\, \chi_{V(P)}^C \, \mathrm{e}^{i\phi_{V(P)}^C}\right)\, .
\end{aligned}
\end{align}
In the above amplitude formulas, the prefactor $2\, \mathbf{p_1} \cdot \mathbf{p_2}$ 
is evaluated in the $P_2 P_3$ rest frame.
The middle part of the amplitude formulas arise from the intermediate process 
$D \to P_1 V$. 
In Eqs.(\ref{eq:T}) and (\ref{eq:C}), the subscripts $P_1 (P_2 P_3)$ and 
$(P_2 P_3) P_1 $ of the $T$ and $C$ amplitudes indicate that the first 
entry ($P_1$ or $P_2 P_3$) is the recoiling particle (or pair) and the 
second is emitted one. 
The superscript $V$ ($P$) on the effective Wilson coefficient $a_2$ 
in Eq.(\ref{a1a2}) specifies that the emitted meson is the intermediate 
vector (pseudoscalar) meson; the same notation applies to the parameters 
$\chi$ and $\phi$ appearing in $a_2$.

The relevant CKM matrix elements involve the light down-type quarks 
$q^{(')} =d,s$. The hadronic matrix elements of operators $O_{1,2}$ 
(whose explicit forms are listed in Eq.(\ref{O12}) below) are expressed 
in terms of the decay constants $f_{P}$ and $f_{V}$ of the pseudoscalar 
and vector mesons, respectively, and the transition form factors  
$F_{1}^{D P_1}$ and $A_{0}^{DV}$ for the $D \to P_1$ and $D\to V$ 
transitions. The variable $s$ in $F_{1}^{D P_1}(s)$ is the invariant mass 
squared of $P_2 P_3$ pair, $s=m^2_{23}=(p_2+p_3)^2$, where $p_2$ 
and $p_3$ are the 4-momenta of $P_2$ and $P_3$, respectively.
It should be notice that, in the FAT approach, the dependences 
on the kinematical variables $s$ in the subsequent analysis of 
Dalitz plot distributions of {\it CP} asymmetries can be captured by 
the form factor $F_{1}^{D P_1}(s)$, in addition to the Breit-Wigner
functions (shown in Eq.(\ref{RBW}) below).

The parameters $\chi^T$ and $\chi_{V(P)}^C$, together with the 
associated strong phases $ \phi_{V(P)}^C$ in Eqs.(\ref{eq:T}) 
and (\ref{eq:C}), represent the nonfactorizable contributions
from operators $O_1$ and $O_2$ to the emission-type amplitudes 
$T$ and $C$, respectively. Analogously, for the annihilation-type 
amplitudes $E$ and $A$ in Eqs.(\ref{eq:E}) and (\ref{eq:A}), 
there are four sets of parameters: 
$\chi_{q(s)}^E, \, \phi_{q(s)}^E$ , and $ \chi_{q(s)}^A, \, \phi_{q(s)}^A $.
Similar to the subscripts $V$  and $P$ in $\chi_{V(P)}^C$,
which distinguish whether the emitted meson is a vector $V$ 
or a pseudoscalar $P$, the subscripts $q$ and $s$ in 
$ \chi_{q(s)}^{E,A}, \, \phi_{q(s)}^{E,A}$ distinguish whether 
the strongly produced quark pair is a light-quark 
pair ($u \bar u$ or $d \bar d$) or a strange-quark pair ($s \bar s$).
This distinction captures the SU(3) breaking effects in the 
annihilation diagrams, in addition to those arising from the 
different decay constant and meson masses.
 Another strong phase, the Glauber phase $ S_\pi$, which does
 not appear explicitly in Eqs.(\ref{eq:E}) and (\ref{eq:A}), has also 
 been included in the calculations of $E$ and $A$ amplitudes
 for decay modes with a pion in the final state. It arises from soft 
 gluon interactions in two-body heavy meson decays and is 
 particularly important for such processes ~\cite{Li:2012cfa, Li:2013xsa}. 
 In total, the nonfactorizable parameters in Eqs.(\ref{eq:T})-(\ref{eq:A}) comprise
 14 unknown quantities:  $\chi^T,\, \chi_{V(P)}^C , \, \chi_{q(s)}^E$ , and 
 $ \chi_{q(s)}^A $, together with their associated strong phases 
 $ \phi_{V(P)}^C , \, \phi_{q(s)}^E $, and $\phi_{q(s)}^A $, as well as
the Glauber phase $ S_\pi$. 
These,  along with the soft scale $\Lambda_\mathrm{QCD}$ entering 
energy scale $\mu$ of the factorizable Wilson coefficients
 $C_{1,2} (\mu)$, need to be determined by a global fit to experimental data.
 
The last factor in Eqs.(\ref{eq:T})-(\ref{eq:A}) arises from the 
subprocess $V \to P_2 P_3$, where the intermediate vector 
resonances are described by the relativistic Breit-Wigner (RBW) distribution, 
and the strong decay matrix element 
$\left\langle  P_2 \left(p_{2}\right) P_3 \left(p_{3}\right) | V (p_V)\right\rangle$
is parametrized in terms of the strong coupling constant $g_{ V P_2 P_3}$.
Specifically, the RBW formalism employed in experimental analyses 
and theoretical modeling of the  
$\rho$,\, $K^*$,\, $\omega$, and $\phi$ resonances in strong decays 
~\cite{BESIII:2021xox,BESIII:2022ewq,BESIII:2022vaf,
Li:2018psm,Ma:2019qlm,Fan:2020gvr,Ma:2020jsb,Wang:2020nel,Wang:2024enc} 
is
\begin{align}\label{RBW}
L^{\mathrm{RBW}}(s)=\frac{1}{s-m_{V}^{2}+i m_{V} \Gamma_{V}(s)}\, ,
\end{align}
where the definition of the energy-dependent width of the vector resonance,
$\Gamma_{V}(s)$, can be found in Ref.~\cite{Zhou:2025nao}.
The coupling constant $g_{ V P_2 P_3}$ can be extracted from the measured 
partial decay width $\Gamma_{V  \to P_2 P_3}$ using the relation
\begin{align}
\Gamma_{V \rightarrow P_{2} P_{3}}
=\frac{2}{3} \frac{p_{c}^{3}}{4 \pi m_{V}^{2}} g_{V \rightarrow P_{2} P_{3}}^{2}\, ,
\end{align}
where $p_c$ is the magnitude of pseudoscalar meson momentum in the rest frame of the vector meson. 
Its numerical value can be determined from experimental data or from theoretical predictions,
such as those of the quark model ~\cite{Bruch:2004py} and QCD sum rule~\cite{Wang:2026sby,Wang:2026vlk}.

Next, we proceed to analyze the amplitudes
of four penguin diagrams shown in Fig.~\ref{penguin}, 
which are governed by the penguin operators $O_{3-6}$.
Their explicit forms are listed in Eq.(\ref{O3456}),
alongside the tree operators $O_{1,2}$ in Eq.(\ref{O12})for comparison:
\begin{align}
\begin{aligned}\label{O12}
O_{1}&=(\bar u_\alpha \, q^\prime_\beta)_{V-A}\, (\bar q_\beta \, c_\alpha)_{V-A}\, ,\\
O_{2}&=(\bar u_\alpha \, q^\prime_\alpha)_{V-A}\, (\bar q_\beta \, c_\beta)_{V-A}\, ,
\end{aligned}
\end{align}
and 
\begin{align}\label{O3456}
\begin{aligned}
O_{3}&=\sum\limits_{q^\prime=u,d,s}(\bar u_\alpha \, c_\alpha)_{V-A}\, (\bar q^\prime_\beta \, q^\prime_\beta)_{V-A} \, ,\\
O_{4}&=\sum\limits_{q^\prime=u,d,s} (\bar u_\alpha \, c_\beta)_{V-A}\, (\bar q^\prime_\beta \, q^\prime_\alpha)_{V-A} \, ,\\
O_{5}&=\sum\limits_{q^\prime=u,d,s}(\bar u_\alpha \, c_\alpha)_{V-A}\, (\bar q^\prime_\beta \, q^\prime_\beta)_{V+A}\, , \\
O_{6}&=\sum\limits_{q^\prime=u,d,s}(\bar u_\alpha \, c_\beta)_{V-A}\, (\bar q^\prime_\beta \, q^\prime_\alpha)_{V+A}\, .\\
\end{aligned}
\end{align}
The factorizable contributions to the penguin amplitudes 
can be calculated within the QCD factorization framework
by simply replacing the Wilson coefficients $C_{1,2}$ in tree amplitudes 
with $C_{3-6}$. Our primary focus, therefore, lies on the nonfactorizable 
contributions of $O_{3-6}$ to penguin topologies 
$PT$, $PC$, $PE$, and $PA$.
By analogy with the tree amplitudes in Eqs.(\ref{eq:T})-(\ref{eq:A}), 
these penguin amplitudes share a similar structure but are
characterized by distinct nonfactorizable parameters.
For the operators $O_{3,4}$, these parameters are 
 $\chi^{PT},\, \chi_{V(P)}^{PC} , \, \chi_{q(s)}^{PE}$ , and 
 $ \chi_{q(s)}^{PA}$, accompanied by their respective strong phases
 $\phi^{PT},\, \phi_{V(P)}^{PC} , \, \phi_{q(s)}^{PE}$ , and 
 $ \phi_{q(s)}^{PA}$.
 For $O_{5,6}$, the corresponding primed
set $\chi^{PT^\prime},\, \chi_{V(P)}^{PC^\prime} , \, \chi_{q(s)}^{PE^\prime}$ , and 
 $ \chi_{q(s)}^{PA^\prime}$, and
 $\phi^{PT^\prime},\, \phi_{V(P)}^{PC^\prime} , \, \phi_{q(s)}^{PE^\prime}$ , and 
 $ \phi_{q(s)}^{PA^\prime}$ apply.
 In principle, these nonfactorizable parameters should be extracted from experimental data,  
particularly from measurements of $\mathit{CP}$ asymmetries.
However, the current lack of sufficiently precise branching 
ratio measurements and the absence of established $\mathit{CP}$ asymmetries 
for two-body $D$ decays present a significant challenge to the FAT approach
and also to the conventional topological diagram approach.
Within the FAT framework, however, this difficulty can be
circumvented. By exploiting the operator-level  
correspondence between tree and penguin operators,
the nonfactorizable penguin parameters can be directly 
related to those of the tree amplitudes, thereby reducing 
the number of independent unknowns.

Since the $(V-A)(V-A)$ operators $O_{3(4)}$ are related to the tree 
operators $O_{1(2)}$  
by the Fierz identity, the nonfactorizable contributions from $O_{3(4)}$ 
can be parametrized by the same set of nonfactorizable parameters 
as those appearing in the tree amplitudes, e.g., 
$\chi^{PT}=\chi^{T},\, \chi_{V(P)}^{PC}=\chi_{V(P)}^{C}, \, 
\chi_{q(s)}^{PE}=\chi_{q(s)}^{E}$ , and $ \chi_{q(s)}^{PA}=\chi_{q(s)}^{A}$, 
and likewise for their strong phases. In contrast, the nonfactorizable 
contributions arising from the $(V-A)(V+A)$ operators $O_{5,6}$ 
require to be treated separately. We therefore proceed to analyze
 their nonfactorizable contributions to individual penguin amplitudes,
$PT$, $PC$, $PE$,and $PA$ in sequence. 

Given that the $PT$ amplitude is overwhelmingly dominated 
by factorizable contributions, the nonfactorizable contributions 
induced by $O_{3}$ and $O_{5}$ are highly suppressed, 
rendering their mutual difference negligible.
We must thus safely approximate $\chi^{PT^\prime}=\chi^T$ for $O_{5}$ and 
discard the associated strong phase, as specified in Eq.(\ref{PTC35}).
Incorporating the factorizable terms,
the full expression for $PT$ amplitude can be written as follows:
\begin{align}\label{eq:PT}
PT_{P_1(P_2 P_3)}&=-2\mathbf{p_1} \cdot \mathbf{p_2}\, \sqrt{2}\, G_F\, V^*_{cb}V_{ub}\, a_4(\mu)\, f_V \, m_V\, 
F_1^{DP}(s)\, \frac{g_{ V P_2 P_3}} {s-m_{V}^{2}+i m_{V} \Gamma_{V}(s)} \, ,\\
PT_{(P_2 P_3)P_1}&=-2\mathbf{p_1} \cdot \mathbf{p_2}\,\sqrt{2}\, G_F\, V^*_{cb}V_{ub}\, [a_4(\mu)-r_\chi a_6(\mu)]\, 
f_P\, m_V\, A_0^{DV}(m_P^2)\, \frac{g_{ V P_2 P_3}} {s-m_{V}^{2}+i m_{V} \Gamma_{V}(s)} \, ,\nonumber
\end{align}
with the effective Wilson coefficients
\begin{align}\label{PTC35}
\begin{aligned}
 a_4(\mu)&=C_4(\mu)+C_3(\mu)\left({1\over N_c} + \chi^T\right),\\
a_6(\mu)&=C_6(\mu)+{C_5(\mu)} \left({1\over N_c}+\chi^{T} \right)\, .
\end{aligned}
\end{align}
The chiral factor in Eq.(\ref{eq:PT}) is $r_\chi=2m^P_0/m_c$.

The penguin annihilation diagram $PA$ share the same 
topological structure as $PT$, differing solely in gluon interactions. 
Within the framework of QCD factorization, it is therefore regarded 
as a power correction to the $PT$ amplitude. Its contribution is 
according absorbed into the nonfactorizable parameter of $PT$ 
via $\chi^T$, following the treatment adopted for $B$ meson 
decays in Ref.~\cite{Zhou:2016jkv}.

The nonfactorizable contributions to color-suppressed $PC$ 
amplitude form $O_{4}$ and $O_{6}$ are found to be identical 
in the PQCD analyses~\cite{Zou:2013ez}. 
We thus set $\chi_{V(P)}^{PC^\prime}=\chi_{V(P)}^{PC}=\chi_{V(P)}^{C}$
for the $PC$ amplitude,
and likewise for their strong phases.
The resulting expression is given as
\begin{align}\label{eq:PC}
\begin{aligned}
 PC_{P_1(P_2 P_3)}&=-2\mathbf{p_1} \cdot \mathbf{p_2}\,\sqrt{2}\, G_F\, V^*_{cb}V_{ub}\, \left[a_3^{V}(\mu)+a_5^{V}(\mu)\right]\, 
f_V\, m_V\, F_1^{DP}(s)\, \frac{g_{ V P_2 P_3}} {s-m_{V}^{2}+i m_{V} \Gamma_{V}(s)} \, ,\\
PC_{(P_2 P_3)P_1}&=-2\mathbf{p_1} \cdot \mathbf{p_2}\, \sqrt{2}\, G_F\, V^*_{cb}V_{ub}\, \left[a_3^P(\mu)-a_5^P(\mu)\right]\, 
f_P\, m_V\, A_0^{DV}(m_P^2)\, \frac{g_{ V P_2 P_3}} {s-m_{V}^{2}+i m_{V} \Gamma_{V}(s)} \, ,
\end{aligned}
\end{align}
with the effective Wilson coefficients
\begin{align}
\begin{aligned}
a_3^{V(P)}(\mu)&=C_3(\mu)+C_4(\mu) \left({1\over N_c}+
\chi_{V(P)}^{C} \mathrm {e}^{i\, \phi_{V(P)}^{C} }\right) \, ,\\
a_5^{V(P)}(\mu)&=C_5(\mu)+C_6(\mu) \left({1\over N_c}-
\chi_{V(P)}^{C} \mathrm {e}^{i\, \phi_{V(P)}^{C} }\right)\, .
\end{aligned}
\end{align}
where the minus sign in front of $\chi_{V(P)}^{C}$ of $a_5^{V(P)}$ is canceled 
by the minus sign in front of $a_5^P$ in Eq.(\ref{eq:PC}), therefore ensuring 
$\chi_{V(P)}^{PC^\prime}=\chi_{V(P)}^{PC}=\chi_{V(P)}^{C}$ for $O_{4,6}$.

For the $PE$ amplitude, PQCD analyses in Ref.~\cite{Zou:2013ez} 
have shown that the nonfactorizable contributions 
from $O_{4}$ and $O_{6}$ are identical. We may therefore
parametrize $PE$ using the same nonfactorizable parameters 
as those in $E$ amplitude, yielding
\begin{align}\label{eq:PE}
 PE_{P_1P_2 P_3}&=-2\mathbf{p_1} \cdot \mathbf{p_2}\,\sqrt{2}\, G_F\, V^*_{cb}V_{ub}\, 
[C_4(\mu)\,  -\, C_6(\mu) ]\, 
 \chi^{E}_{q,s} \, \mathrm{e}^{i\phi^{E}_{q,s}}\,
f_D\, m_V \, {f_P\over f_\pi}{f_V\over f_\rho}\,  
\frac{g_{ V P_2 P_3}} {s-m_{V}^{2}+i m_{V} \Gamma_{V}(s)} \, .
\end{align}

In the subsequent analysis of {\it CP} asymmetry, we also 
incorporate contributions from quark-loops corrections
and chromomagnetic penguin operators, whose effects
are absorbed into an effective redefinition of 
the Wilson coefficients $C_{3-6}$ as done 
in Ref.~\cite{Beneke:1999br,Beneke:2000ry,Beneke:2003zv}.
For $D$ decays,
the explicit expressions can be referred to Ref.~\cite{Li:2013xsa} as
\begin{align}\label{cqO8g}
\begin{aligned}
C_{3,5}(\mu) & \to C_{3,5}(\mu)\, -\, \frac{\alpha_s(\mu)}{8 \pi N_c}\, \sum_{q=d,s}
\frac{V_{cq}^* V_{uq}}{V_{cb}^* V_{ub}}\, C^q(\mu,  \langle l^2 \rangle)\, 
+\, \frac{\alpha_s(\mu)}{4 \pi N_c}\, \frac{m_c^2}{\langle l^2 \rangle} \, [C_{8g}(\mu)\, +\, C_5(\mu) ]\, ,\\
C_{4,6}(\mu) & \to C_{4,6}(\mu)\, +\, \frac{\alpha_s(\mu)}{8 \pi }\, \sum_{q=d,s}
\frac{V_{cq}^* V_{uq}}{V_{cb}^* V_{ub}}\, C^q(\mu,  \langle l^2 \rangle)\, 
-\, \frac{\alpha_s(\mu)}{4 \pi }\, \frac{m_c^2}{\langle l^2 \rangle} \, [C_{8g}(\mu)\, +\, C_5(\mu) ]\, ,
\end{aligned}
\end{align}
where the second term on the right-hand side arises from
quark-loop corrections to the tree operators, while the third term
originates from the chromomagnetic penguin contribution.
The function $C^q$ is given by
\begin{align}\label{qurkloopCq}
C^q(\mu,  \langle l^2 \rangle) = \left[ -\, 4 \int_0^1 \mathrm{d} x x(1-x) 
\mathrm{ln}\frac{m_q^2-x(1-x) \langle l^2 \rangle}{\mu^2}\,  -\, \frac{2}{3}\, \right] C_2(\mu)\, ,
\end{align}
where $\langle l^2 \rangle$ denotes the averaged invariant mass squared of the 
virtual gluon emitted from the quark loop, taken to be $(P_P/2 +P_V/2)^2=m_D^2/4$
following Ref.~\cite{Li:2013xsa}. Notably, when $m_q^2 \ll \langle l^2 \rangle$,
the integral in Eq.(\ref{qurkloopCq}) generates
a large imaginary part, thereby inducing a sizable shift in 
the strong phases of the penguin amplitudes.
Both the chromomagnetic penguin contribution and particularly quark-loops 
corrections can influence  penguin-induced {\it CP} asymmetries a lot. 

The {\it CP} asymmetry for $D  \to  P_1 P_2 P_3$ is defined as
\begin{align}\label{ACP}
A_{CP}=\frac{\Gamma(D  \to  P_1 P_2 P_3)-\Gamma(\bar D  \to  \overline{P_1 P_2 P_3})}
{\Gamma(D  \to  P_1 P_2 P_3)+\Gamma(\bar D  \to  \overline{P_1 P_2 P_3})}
\end{align}
where the decay width $\Gamma (D \to  P_1 P_2 P_3)$ is obtained 
by integrating the differential decay width over the invariant mass region.
The differential decay width reads
\begin{align}\label{dwidth}
\begin{aligned}
d \, \Gamma=&d\, s  \,  \frac{1}{(2 \pi)^3}\,
\frac{(\left|\mathbf{p_1} \| \mathbf{p}_{2}\right|\,)^3}{6 m_D^3}\, | \mathcal{A}(s)|^2\, , \\
\end{aligned}
\end{align}
where $|\mathbf{ p_{1}} |$ and $|\mathbf{ p_{2}} |$ are the magnitudes 
of the three-momenta of the particles $P_1$ and $P_2$, repectively.
The amplitudes $\mathcal{A}(s)$ is given in Eqs.(\ref{eq:T})-(\ref{eq:A}) and 
 Eqs.(\ref{eq:PT})-(\ref{eq:PE}), up to the common prefactor  
$2\, \mathbf{p_1} \cdot \mathbf{p_2}$.
In the following, we will use the differential decay width of Eq.(\ref{dwidth})
to analyze the Dalitz plot distribution of  {\it CP} asymmetry.

\section{Numerical Results of {\it CP} asymmetry}\label{sec:3}
The input parameters used in this work include the CKM matrix elements, 
Wilson coefficients $C_{1-6}$ and $C_{8g}$, decay constants $f_{P,V}$, 
form factors $F_1^{D-P}$ and $A_0^{D-V}$, as well as hadronic parameters 
(meson masses $m_{P,V}$, vector-resonance widths $\Gamma_0$, and 
strong coupling constants $g_{V P_2 P_3}$). These are taken to be the 
same as those employed in the analyses of $D \to PV $ decays~\cite{Zheng:2025ryf}
and $D \to P_1(V\to) P_2P_3$ branching fractions~\cite{Zhou:2025nao},
and are therefore not listed here to avoid redundancy. 

The nonfactorizable parameters of the topological diagram amplitudes 
in Eqs.~(\ref{eq:T})-(\ref{eq:E}) comprise 15 free parameters:
the magnitudes $\chi^T,\, \chi_{V(P)}^C , \, \chi_{q(s)}^E, \text{and}\, \chi_{q(s)}^A $, 
together with their associated phases $\phi_{V(P)}^C , \, \phi_{q(s)}^E$, and $\phi_{q(s)}^A$,  
the phase factor $S_\pi$ (which enters as $\mathrm{e}^{i\, S_\pi}$ multiplying the 
$E(A)_{\pi (P_2P_3)}$ terms in Eq.~(\ref{eq:E}) ),  
and the soft scale $\Lambda_{\mathrm{QCD}}$ that sets the renormalization 
scale $\mu$ of the Wilson coefficients.
These parameters are extracted through a global fit to 41 experimental 
measurements of $D \to PV$ decays
with significance exceeding $3 \sigma$~\cite{ParticleDataGroup:2024cfk}, 
as compiled in Ref.~\cite{Zheng:2025ryf},
\begin{align}\label{parameter}
\begin{aligned}
\chi^{T}=-0.29 \pm 0.01,~~~& \\
\chi_P^{C}=0.47 \pm 0.02,~~~&\phi_P^{C}=-2.77 \pm 0.12,\\
\chi_V^{C}=0.41 \pm 0.01,~~~&\phi_V^{C}=2.62\pm 0.02, \\
\chi_q^{E}=0.13\pm0.01,~~~&\phi_q^{E}=2.68\pm 0.10, \\
\chi_s^{E}=0.24\pm0.01,~~~&\phi_s^{E}=-2.76\pm 0.07, \\
\chi_q^{A}=0.099\pm0.003,~~~&\phi_q^{A}=-2.08\pm 0.16, \\
\chi_s^{A}=0.18\pm0.01,~~~&\phi_s^{A}=2.62\pm 0.10, \\
\Lambda_\mathrm{QCD}=(0.24\pm0.01)~&\mathrm{GeV},S_\pi=-1.80\pm 0.17,
\end{aligned}
\end{align}
yielding a fitted $\chi^2/\mathrm{d.o.f.}=6.2$. 

Using the fitted parameters, we predict the {\it CP} asymmetries of 
$D \to  P_1 (V \to ) P_2 P_3$ decays, which are presented
in Table~\ref{CP_tree} and Tables~\ref{CP_penguinD0},~\ref{CP_penguinDs+}  
of subsection~\ref{subsecB} for tree diagram induced
{\it CP} asymmetries and for those arising from tree and penguin interference,
respectively.
For comparison, we also list the {\it CP} asymmetries of two-body $D \to  P V$
decays in Table~\ref{directCP} of subsection~\ref{subsecA}.
These tables additionally specify the intermediate resonance decays,
and topological contributions with symbols such as $T_{PV,PV},C_{PV,PV}, E, A$ 
and penguin amplitudes $PT, PC, PE$ listed in the second column to facilitate 
the analysis of their interferences. 
The subsequent column presents the numerical results with uncertainties:
the first uncertainty arises from the nonperturbative parameters 
in Eq.~(\ref{parameter}), while the second and third are estimated 
by varying the form factors by 10\% and unmeasured decay constants by  5\%,
respectively. 
It is worth noting that the large hadronic uncertainties associated with 
form factors and decay constants, which are prominent in branching fractions,
largely cancel out in the {\it CP} asymmetries.
The Dalitz plots distributions of the {\it CP} asymmetries for $D \to  P_1  P_2 P_3$ 
are analyzed in subsection~\ref{LocCP}.
\subsection{ {\it CP} asymmetries in two-body $D \to PV$ decays }\label{subsecA}
In this section, we revisit the {\it CP} asymmetries of two-body 
$D \to PV$ decays studied in Ref.~\cite{Zheng:2025ryf} in order to 
emphasize several important points. The {\it CP} asymmetries 
are listed in Table~{\ref{directCP} }, where the second column 
gives the tree and penguin topological amplitudes that contribute. 
The direct $\mathit{CP}$ asymmetries in the third column arise 
from the interference between tree and penguin amplitudes. 
The final results in the fourth column are obtained by further 
incorporating the chromomagnetic penguin (cm) and quark 
loop (ql) contributions, which are absorbed into the penguin 
Wilson coefficients as specified in~Eq.(\ref{cqO8g}).
\begin{table}[tbhp]
\caption{Direct $\mathit{CP}$ asymmetries of $D \to P V$ decays, in the units 
of $10^{-3}$. The last column also lists the contributions
from chromomagnetic penguins and quark-loops corrections.}
 \label{directCP} 
 \vspace{0.2cm}
\scalebox{0.88}{
\centering
\begin{tabular}{cccc}\hline\hline
  ~~~~Modes ~~~~~~~~& ~~~~~~~~Amplitudes ~~~~~~~~ & ~~~~~~~~$A_{CP}$~~~~~~~~~~ &~~~~~~ ~~~~$A_{CP}^\mathrm{+cm,ql}$ ~~~~~~ \\\hline
  $D^0$$\to$$\pi^+$$\rho^-$ & $T_{VP}, E$, $PT$, $PE$       & $-0.04\pm0.01\pm0.00\pm0.00$ & $0.001\pm0.009\pm0.003\pm0.003$ \\

  $D^0$$\to$$\pi^0$$\rho^0$ & $C_{PV}$,$C_{VP}, E$, $PT$, $PC$, $PE$ & $0.01\pm0.00\pm0.00\pm0.00$ & $-0.06\pm0.00\pm0.00\pm0.00$ \\

  $D^0$$\to$$\pi^0$$\omega$ & $PT$, $PC$, $PE$ & $-0.03\pm0.04\pm0.02\pm0.01$ & $9.08\pm1.43\pm1.07\pm0.62$ \\

  $D^0$$\to$$\pi^0$$\phi$ & $C_{PV}$, $PC$                 & $-0.04\pm0.01\pm0.00\pm0.00$ & $-4.21\pm0.31\pm0.00\pm0.00$ \\

  $D^0$$\to$$\pi^-$$\rho^+$ & $T_{PV}, E$, $PT$, $PE$         & $0.03\pm0.01\pm0.00\pm0.00$ & $-0.08\pm0.01\pm0.00\pm0.00$ \\

  $D^0$$\to$$K^+$$K^{*-}$ & $T_{VP}, E$, $PT$, $PE$         & $0.07\pm0.01\pm0.01\pm0.01$ & $0.03\pm0.01\pm0.01\pm0.01$ \\

  $D^0$$\to$$K^0$$\overline{K}^{*0}$    & $E$, $PE$           & $-1.07\pm0.16\pm0.00\pm0.01$ & $-1.07\pm0.16\pm0.00\pm0.01$ \\

  $D^0$$\to$$\overline{K}^0$$K^{*0}$   & $E$, $PE$            &$-1.07\pm0.16\pm0.00\pm0.01$ & $-1.07\pm0.16\pm0.00\pm0.01$ \\

  $D^0$$\to$$K^-$$K^{*+}$ & $T_{PV}, E$, $PT$, $PE$      & $-0.02\pm0.01\pm0.00\pm0.00$ & $0.15\pm0.01\pm0.00\pm0.00$ \\

  $D^0$$\to$$\eta$$\rho^0$ & $C_{PV}$,$C_{VP}, E$, $PT$, $PC$, $PE$,  & $1.02\pm0.13\pm0.09\pm0.04$ & $1.06\pm0.15\pm0.08\pm0.04$ \\

  $D^0$$\to$$\eta$$\omega$ & $C_{PV}$,$C_{VP}, E$, $PT$, $PC$, $PE$  & $-0.16\pm0.03\pm0.00\pm0.00$ & $1.68\pm0.09\pm0.18\pm0.06$ \\

  $D^0$$\to$$\eta$$\phi$ & $C_{PV}, E$, $PC$, $PE$               & $-0.04\pm0.00\pm0.01\pm0.01$ & $-1.00\pm0.43\pm0.74\pm0.36$ \\

  $D^0$$\to$$\eta'$$\rho^0$ & $C_{PV}$,$C_{VP}, E$, $PT$, $PC$, $PE$  & $-0.02\pm0.03\pm0.00\pm0.00$ & $0.29\pm0.06\pm0.04\pm0.01$ \\

  $D^0$$\to$$\eta'$$\omega$ & $C_{PV}$,$C_{VP}, E$, $PT$, $PC$, $PE$  & $0.29\pm0.23\pm0.02\pm0.01$ & $5.37\pm0.56\pm0.58\pm0.19$ \\


  $D^+$$\to$$\pi^+$$\rho^0$ & $T_{VP}$,$C_{PV}, A$, $PT$, $PC$     & $-1.65\pm0.12\pm0.46\pm0.16$ & $-1.35\pm0.11\pm0.63\pm0.22$ \\

  $D^+$$\to$$\pi^+$$\omega$ & $T_{VP}$,$C_{PV}, A$, $PT$, $PC$   & $0.32\pm0.07\pm0.30\pm0.10$ & $-10.32\pm2.60\pm0.58\pm0.43$ \\

  $D^+$$\to$$\pi^+$$\phi$ & $C_{PV}$, $PC$                        & $-0.04\pm0.01\pm0.00\pm0.00$ & $-4.15\pm0.31\pm0.00\pm0.00$ \\

  $D^+$$\to$$\pi^0$$\rho^+$ & $T_{PV}$,$C_{VP}, A$, $PT$, $PC$         & $-0.15\pm0.04\pm0.06\pm0.02$ & $-0.40\pm0.04\pm0.09\pm0.03$ \\

  $D^+$$\to$$K^+$$\overline{K}^{*0}$ & $T_{VP}, A$, $PT$       & $0.25\pm0.05\pm0.04\pm0.02$ & $0.21\pm0.05\pm0.03\pm0.02$ \\

  $D^+$$\to$$\overline{K}^0$$K^{*+}$ & $T_{PV}, A$, $PT$       & $0.08\pm0.02\pm0.01\pm0.00$ & $0.24\pm0.02\pm0.01\pm0.01$ \\

  $D^+$$\to$$\eta$$\rho^+$ & $T_{PV}$,$C_{VP}, A$, $PT$, $PC$        & $4.00\pm1.31\pm2.76\pm1.06$ & $4.11\pm1.50\pm2.42\pm0.94$ \\

  $D^+$$\to$$\eta'$$\rho^+$ & $T_{PV}$,$C_{VP}, A$, $PT$, $PC$        & $-0.04\pm0.01\pm0.01\pm0.00$ & $0.28\pm0.03\pm0.03\pm0.01$ \\

  $D_s^+$$\to$$\pi^+$$K^{*0}$ & $T_{VP}, A$, $PT$              & $-0.22\pm0.04\pm0.03\pm0.02$ & $-0.17\pm0.05\pm0.03\pm0.02$ \\

  $D_s^+$$\to$$\pi^0$$K^{*+}$ & $C_{VP}, A$, $PT$, $PC$      & $-0.58\pm0.06\pm0.05\pm0.04$ & $-0.52\pm0.06\pm0.05\pm0.04$ \\

  $D_s^+$$\to$$K^+$$\rho^0$ & $C_{PV}, A$, $PT$, $PC$          & $0.07\pm0.01\pm0.02\pm0.01$ & $-0.08\pm0.01\pm0.02\pm0.01$ \\

  $D_s^+$$\to$$K^+$$\omega$ & $C_{PV}, A$, $PT$, $PC$          & $-0.13\pm0.02\pm0.02\pm0.01$ & $5.06\pm0.24\pm0.06\pm0.03$ \\

  $D_s^+$$\to$$K^+$$\phi$ & $T_{VP}$,$C_{PV}, A$, $PT$, $PC$           & $0.28\pm0.04\pm0.13\pm0.04$ & $3.40\pm1.00\pm3.92\pm1.23$ \\

  $D_s^+$$\to$$K^0$$\rho^+$ & $T_{PV}, A$, $PT$                & $0.10\pm0.01\pm0.01\pm0.01$ &$-0.01\pm0.01\pm0.01\pm0.01$ \\

  $D_s^+$$\to$$\eta$$K^{*+}$ & $T_{PV}$,$C_{VP}, A$, $PT$, $PC$         & $-0.16\pm0.02\pm0.06\pm0.02$ & $0.03\pm0.05\pm0.06\pm0.02$ \\

  $D_s^+$$\to$$\eta'$$K^{*+}$ & $T_{PV}$,$C_{VP}, A$, $PT$, $PC$     & $-0.06\pm0.02\pm0.02\pm0.01$ & $-0.15\pm0.02\pm0.05\pm0.02$ \\
  \hline\hline
 \end{tabular}
}
\end{table}

First, as shown in Table~\ref{directCP}, the {\it CP} asymmetries 
for $D^0 \to \pi^{\pm} \rho^{\mp}$ and $D^0 \to K^{\pm} K^{* \mp}$ 
are of order $10^{-5}$,  which is two orders of magnitude smaller 
than those of the corresponding $D \to PP$ modes, namely 
$A_{CP} (D^0 \to \pi^+ \pi^-)$ and $A_{CP}  (D^0 \to K^+ K^{-})$. 
A detailed analysis is presented below, taking $D^0 \to \pi^{+} \rho^{-}$ 
as an example:
\begin{align}
a_{CP}(\pi^{+} \rho^{-})=- 2\, r\, \mathrm{sin} \gamma \,
 \vert \frac{PT\, +\, PE\,}{T\, +\, E}\vert \mathrm{sin} \delta^{\pi\rho}
\sim 1.3 \times 10^{-3}\, \lvert \frac{PT\, +\, PE\,}{T\, +\, E}\rvert
 \mathrm{sin} \delta^{\pi\rho}\, ,
\end{align}
where $r=\vert V_{cb}^* V_{ub}/(V_{cd(s)}^*V_{ud(s)} )\vert$, 
$\gamma$ is the {\it CP}-violating weak phase, and 
$\delta^{\pi \rho}$ denotes the relative strong phase 
between the tree and penguin amplitudes.
The dominant difference between the {\it CP} asymmetries 
of $\pi^+ \rho^-$ and $\pi^+ \pi^-$ lies in the $PE$ contribution. 
For the $\pi^+ \pi^-$ mode, the nonfactorizable part of $PE$
takes the form $PE \sim C_4 \, +\, C_6 \, \chi^E \phi^E$,
whereas for the $\pi^+ \rho^-$ mode, one has 
$PE \sim C_4 \, -\, C_6 \, \chi^E \phi^E$. 
In the latter case, the two terms proportional to the Wilson 
coefficients $C_{4}$ and $C_{6}$ nearly cancel each other.
Consequently, $A_{CP}(\pi^{+} \rho^{-})$ can reach $10^{-3}$ 
only if $PE/E \sim \mathcal{O}(1)$, a condition realized
 in the $\pi^+ \pi^-$ mode.

In Ref.\cite{Cheng:2021yrn}, the authors applied QCDF to the penguin 
topological amplitudes $PT$ and $PE$, and obtained 
$A_{CP}(\pi^{+} \rho^{-})$ and $A_{CP}(K^{+} K^{*-})$ of order 
$10^{-5}$. To bring the $A_{CP}$ values in $PV$ modes up to
the same order of magnitude as those in the $PP$ sector, 
the long-distance contributions to $PE$ from FSI must be included. 
In this picture, FSI on $PE$ is assumed to be comparable
to those associated with the exchange topology $E$, 
eg. $PE \sim E$, which naturally enhances the {\it CP} asymmetries 
and brings them into consistency with the $PP$ modes. 
In our analysis, if the nonfactorizable contributions from $O_4$ and 
$ O_6$ are parametrized independently as  
$PE \sim C_4 \, \chi^E \phi^E - \, C_6 \,  \chi^{PE} \phi^{PE}$, with
the two phases $\phi^E$ and $\phi^{PE}$ opposite in sign,
the resulting amplitude structure becomes analogous to that 
in the $PP$ sector. However, the available data are insufficient 
to determine these phases, so we follow the PQCD analysis~\cite{Zou:2013ez}, 
 in which the nonfactorizable contributions from $O_4$ and $O_6$ are equal.
The {\it CP} asymmetries of $D^0 \to \pi^{\pm} \rho^{\mp}$ and 
$D^0 \to K^{\pm} K^{* \mp}$ await experimental confirmation.  
The other modes listed in Table~\ref{directCP} have $A_{CP}$ 
values of ranging from $\mathcal{O}(10^{-4}) -\mathcal{O}(10^{-3})$, 
within the reach of current experimental measurements such as 
those of LHCb (reaching the precision of $\mathcal{O}(10^{-4})$),
are therefore promising candidates for 
future experimental observation.

Second, the presence of {\it CP} asymmetries in
$D^0 \to \bar K^0 K^{*0}$ and $D^0 \to K^0 \bar  K^{*0}$ 
indicates that SU(3) breaking effects must be taken into account.
We have incorporated such effects in the 
$E$ topology through two sets of nonfacorizable 
parameters, $\chi_{q}^E, \, \phi_{q}^E$ and 
$\chi_{s}^E, \, \phi_{s}^E$.
This yields sizable {\it CP} asymmetries, reaching $\mathcal{O}(10^{-3})$.
It is noted that $A_{CP}(D^0 \to \bar K^0 K^{*0})=-1.07 \times 10^{-3}$ 
agrees well with the predictions of the topological diagram approach,
whereas this is not the case for $A_{CP}(D^0 \to K^0 \bar  K^{*0})$.
The reason is that the topological diagram analysis introduces four 
sets of parameters, namely two additional sets $E_P$ and $E_V$, 
which describe the nonfactorizable contributions when the spectator 
antiquark hadronizes into a pseudoscalar $P$ or a vector $V$ meson,
respectively.
The difference between $E_P$ and $E_V$ then accounts for the 
difference between the {\it CP} asymmetries
of $\bar K^0 K^{*0}$ and $ K^0 \bar K^{*0}$.
 
\subsection{{\it CP} asymmetries in three-body $D \to P_1 (V\to) P_2 P_3$ decays}
\label{subsecB}
Direct {\it CP} asymmetries in hadronic decays requires
the coherent interference of at least two amplitudes
carrying different weak and strong phases.
While such asymmetries typically originate from
loop-level processes, $D$ meson decays offer
a unique scenario where they can be generated
at tree level in singly Cabibbo-suppressed (SCS) decays 
($V_{c d(s)}^*V_{ud(s)}$), as detailed in Table~\ref{CP_tree}. 
In SCS decays, direct {\it CP} asymmetries also stem
from the interference between tree-level 
and $|\Delta C|=1$ penguin amplitudes.
Tables~\ref{CP_penguinD0} and~\ref{CP_penguinDs+} list, for the
$D^0$ and $D^+_{(s)}$ sectors respectively, the direct CP asymmetries induced by
tree-penguin interference, together with the values obtained after the
cm and ql corrections are included. 
These corrections significantly modify the Wilson coefficients 
$C_{3-6}$ as shown in Eq.(\ref{cqO8g}), thereby exerting a substantial
influence on the predicted {\it CP} asymmetries.
\begin{table}[tbhp]
\caption{Direct $\mathit{CP}$ asymmetries of $D \to P_1(V\to)P_2P_3$ 
decays induced by tree-level interferences, in units of $10^{-3}$, denoted by 
$A^\mathrm{FAT}_{CP}$(tree). 
The last column also lists the results from topological diagram approach by $A^\mathrm{TD}_{CP}$(tree)
for comparison.}
 \label{CP_tree} 
 \vspace{0.2cm} 
\scalebox{1}{
\centering
\begin{tabular}{cccc}\hline\hline
Modes & Amplitudes & $A^\mathrm{FAT}_{CP}$(tree) & $A^\mathrm{TD}_{CP}$(tree)\\ 
\hline
 $D^0\to\eta(\rho^0\to)\pi^+\pi^-$ &  $C_{PV}, C_{VP}, E$  & $ 1.02\pm0.13\pm0.12\pm0.04$ &$0.45\pm0.03$\\
  $D^0\to\eta(\rho^0\to)K^+K^-$ &  $C_{PV}, C_{VP}, E$  & $1.12\pm0.16\pm0.06\pm0.02$&\\
  $D^0\to\eta(\rho^0\to)K^0\bar{K^0} $ &  $C_{PV}, C_{VP}, E$  & $1.12\pm0.16\pm0.06\pm0.02$&\\

  $D^0\to\eta'(\rho^0\to)\pi^+\pi^-$ &  $C_{PV}, C_{VP}, E$  & $-0.39\pm0.06\pm0.01\pm0.00$&$-0.65\pm0.06$\\
 
$D^0\to\eta(\omega\to)K^+K^-$ &  $C_{PV}, C_{VP}, E$  & $ -0.13\pm0.02\pm0.00\pm0.00$&$-0.13\pm0.01$\\
  $D^0\to\eta(\omega\to)K^0\bar{K^0}$ &  $C_{PV}, C_{VP}, E$  & $-0.13\pm0.02\pm0.00\pm0.00$&\\
  
    $D^{0}\to K^{0}(\overline{K}^{*0}\to)\pi^+K^-$&   $E$     & $-0.91\pm0.13\pm0\pm0.00$&$-0.03\pm0.02$\\ 
 
  $D^{0}\to \overline{K}^{0}(K^{*0}\to)\pi^-K^+$& $E$     & $-0.91\pm0.16\pm0\pm0.00$&$1.07\pm0.12$\\ 
  

  $D^+\to\eta(\rho^+\to)\pi^+\pi^0$ & $T_{PV}, C_{VP}, A$        & $3.67\pm 0.96\pm2.51\pm0.83$&$-1.85\pm0.51$\\
  $D^+\to\eta(\rho^+\to)K^+\bar{K^0}$ & $T_{PV}, C_{VP}, A$       & $3.16\pm0.94 \pm2.22\pm0.78$&\\

  $D^+\to\eta'(\rho^+\to)\pi^+\pi^0$ & $T_{PV}, C_{VP}, A$       & $-0.10\pm0.05\pm0.00\pm0.00$&$0.23\pm0.05$\\

  $D^{+}\to K^{+}(\overline{K}^{*0}\to)\pi^+K^-$&    $T_{VP}, A$             &$0.20\pm0.04\pm0.03\pm0.02$&$-0.11\pm0.01$\\ 

  $D^{+}\to\overline{K}^{0}(K^{*+}\to)\pi^0K^+$&    $T_{PV}, A$              &$0.10\pm0.02\pm0.01\pm0.01$&$-0.04\pm0.01$\\ 

$D_s^+\to K^+(\rho^0\to)\pi^+\pi^-$ & $C_{PV}, A$          & $0.20\pm0.04\pm0.02\pm0.01$&$0.14\pm0.03$\\
  $D_s^+\to K^+(\rho^0\to)K^+K^-$ & $C_{PV}, A$          & $0.15\pm0.04\pm0.01\pm0.01$&\\
  $D_s^+\to K^+(\rho^0\to)K^0\bar{K^0}$ & $C_{PV}, A$          & $0.15\pm0.04\pm0.01\pm0.01$&\\
  
   $D_s^+\to K^0(\rho^+\to)\pi^+\pi^0$ & $T_{PV}, A$              & $0.12\pm0.01\pm0.01\pm0.01$&$0.06\pm0.02$\\
  $D_s^+\to K^0(\rho^+\to)K^+\bar{K^0}$ & $T_{PV}, A$                & $0.08\pm0.01\pm0.01\pm0.01$&\\
  
  $D^{+}_{s}\to K^{+}(\omega\to)K^+K^-$&  $C_{PV}, A$    &$-0.14\pm0.01\pm0.01\pm0.01$&$-0.15\pm0.03$\\ 
  $D^{+}_{s}\to K^{+}(\omega\to)K^0\bar{K^0}$&  $C_{PV}, A$    &$-0.14\pm0.01\pm0.01\pm0.01$&\\

  $D_s^+\to\pi^+(K^{*0}\to)\pi^-K^+$ & $T_{VP}, A$             & $-0.18\pm0.04\pm0.02\pm0.02$&$0.18\pm0.02$\\

  $D_s^+\to\pi^0(K^{*+}\to)\pi^0K^+$ & $C_{VP}, A$      & $-0.33\pm0.02\pm0.04\pm0.03$&$0.13\pm0.02$\\

  $D^{+}_{s}\to\eta(K^{*+}\to)\pi^0K^+$& $T_{PV}, C_{VP}, A$ &$-0.44\pm0.04\pm0.15\pm0.06$&$1.18\pm0.23$\\ 

  $D^{+}_{s}\to\eta^{'}(K^{*+}\to)\pi^0K^+$& $T_{PV}, C_{VP}, A$ &$0.14\pm0.02\pm0.03\pm0.01$&$-0.19\pm0.04$\\ 

  \hline\hline
 \end{tabular}
}
\end{table}

Table~\ref{CP_tree} collects the {\it CP} asymmetries for
$D_{(s)} \to P_1 (\rho \to)  \pi \pi$ and
$D_{(s)} \to P_1 (K^* \to ) K \pi$, together with those for
$D_{(s)} \to P_1 (\rho  \to) K K$ 
and $D_{(s)} \to P_1 (\omega \to)  K K$  
induced by Breit-Wigner tail (BWT) effects.
It is noteworthy that, although the branching fractions of 
BWT-mediated decays are suppressed, 
their {\it CP} asymmetries are comparable in 
magnitude to those arising from on-shell resonances.
For the $D_{(s)} \to P_1 (K^* \to) K \pi$ modes, 
we explicitly list the channels involving  $u \bar u$ sea-quark contributions,
namely $K^{*0} \to  K^+ \pi^-$, $ \bar{K}^{*0} \to  K^- \pi^+$, and 
$ K^{*-} \to  K^- \pi^0$.
For the decays driven by $d \bar d$ sea quark pairs,
$ K^{*0} \to  K^0 \pi^0$, $ \bar{K}^{*0} \to  \bar{K}^0 \pi^0$ 
and $ K^{*-} \to  \bar{K}^0 \pi^-$, the corresponding {\it CP} 
asymmetries are obtained in the narrow-width approximation by
imposing isospin symmetry on the $K^* \to K \pi $ strong decays.
The largest asymmetries are those of $D^+\to\eta(\rho^+\to) \pi^+ \pi^0$ and 
$D^+\to\eta(\rho^+\to) K^+ \bar K^0$, 
$3.67\times10^{-3}$ and $3.16\times10^{-3}$, respectively.
For these two modes, the second uncertainty is dominant, 
because the form factors are poorly constrained when
the $T$ and $C$ topologies both contribute.
For several other modes, the last two uncertainties are quoted
as $0.00$, indicating that they fall below $0.005$ in units of $10^{-3}$,
rather than as exactly vanishing uncertainties.
All remaining entries fall between $0.08 \times 10^{-3}$
and $1.12 \times 10^{-3}$, within the range already accessible 
to the LHCb experiments discussed above. 
The channels with the smallest uncertainties, 
such as $D_s^+\to K^0(\rho^+\to)\pi^+\pi^0$ and
$D_s^+\to K^+(\omega\to)K^+K^-$, 
are the most favourable for a first comparison.
 
In both the FAT approach and the topological diagram approach,
the nonfactorizable parameters that govern the tree-level {\it CP} 
asymmetries are determined from experimental data. 
For comparison, we list in Table~\ref{CP_tree} the two-body decay 
predictions of the topological diagram approach of
Ref.~\cite{Cheng:2021yrn}. Within the narrow width approximation, 
integrating the invariant mass squared ($s$) distribution over the 
kinematics region of the Dalitz plot gives {\it CP}  asymmetries for 
quasi-two-body decays that are approximately identical to
 those of the corresponding two-body decay with $s$ fixed at
 $m_V^2$. We therefore adopt the two-body results of 
 topological diagram approach directly.
 We find that the modes dominated by $C_{PV}$  are comparable 
 to the topological diagram approach predictions.
For instance, the value for $D^0\to\eta(\omega\to)K^+K^-$
coincides with the topological diagram result ($-0.13 \times 10^{-3}$), 
and those for $D_s^+\to K^+(\omega \to)K^+K^-$
and $D_s^+\to K^+(\rho^0\to)\pi^+\pi^-$ differ by less than a factor of two.
 This can be attributed to the similar strong phase of $C_{PV}$ amplitude,
 namely, our value $\phi_V^C=2.62$ is close to the value $\delta_{C_p}=3.50$
 in the topological diagram approach.
 The disagreements are concentrated in two groups. The first comprises the
$E$-topology channels $D^0\to K^0(\bar K^{*0}\to)\pi^+K^-$ and
$D^0\to\bar K^0(K^{*0}\to)\pi^-K^+$. We obtain the same value,
$-0.91\times10^{-3}$, for both, whereas the topological diagram approach gives
$-0.03\times10^{-3}$ and $1.07\times10^{-3}$, respectively. This is the
behaviour expected from the discussion above, since in that approach the two
modes are distinguished by the independent parameters $E_P$ and $E_V$, while in
our treatment both are governed by the same set $\chi_{q,s}^E$ and
$\phi_{q,s}^E$.
 The second group involves the $T$-dominated channels, 
 $D^+ \to K^+ (\bar K^{*0} \to) \pi^+ K^-$, 
  $D^+ \to \bar K^0 (K^{*+} \to) \pi^0 K^+$, 
   $D_s^+ \to \pi^+ (K^{*0} \to) \pi^- K^+$, 
   and the $T$- and $C_{VP}$-dominated modes
     $D^+ \to \eta (\rho^+ \to) \pi^+ \pi^0$,
      $D^+ \to \eta^\prime (\rho^+ \to) \pi^+ \pi^0$,
   $D_s^+\to \eta (K^{*+}\to)\pi^0 K^+$,
    $D_s^+\to\eta^\prime (K^{*+}\to) \pi^0 K^+$, 
for which the two approaches differ in sign and the magnitudes
are off by a factor of two to three, as is the most evident for
$D_s^+\to\eta(K^{*+}\to)\pi^0K^+$ ($-0.44 \times 10^{-3}$ versus $1.18\times 10^{-3}$).
This is because the strong phase of $T$  is fixed to zero in our results,
whereas it reaches the value of $61^\circ$ in the topological diagram approach,
so that the relative phases between $T$ and $A$, and between $T$ and $C_{VP}$
differ in the two approaches.
These differences reflect the different treatment of the individual amplitudes,
in particular of SU(3) breaking effects.

 \begin{table}[tbhp]
\caption{Direct $\mathit{CP}$ asymmetries of $D^0 \to P_1(V\to)P_2P_3$ 
decays induced by tree-penguin interference, in units of $10^{-4}$.
The last two columns list the results without and with the chromomagnetic 
penguins and quark loops corrections, denoted by $A_{CP}$ and 
$A_{CP}^\mathrm{+cm, ql}$, respectively.}
 \label{CP_penguinD0} 
 \vspace{0.3cm} 
\scalebox{0.90}{
\centering
\begin{tabular}{cccc}\hline\hline
Modes & Amplitudes & $A_{CP}$ & $A_{CP}^\mathrm{+cm, ql}$\\ 
\hline
  $D^0\to\pi^+(\rho^-\to)\pi^-\pi^0$ & $T_{VP}, E, PT, PE$       & $-0.36\pm0.09\pm0.02\pm0.01$ & $0.02\pm0.09\pm0.03\pm0.02$ \\
  $D^0\to\pi^+(\rho^-\to)K^-K^0$ &  $T_{VP}, E, PT, PE$       & $-0.36\pm0.09\pm0.02\pm0.01$ & $0.02\pm0.09\pm0.03\pm0.02$ \\

  $D^0\to\pi^-(\rho^+\to)\pi^+\pi^0$ & $T_{PV}, E, PT, PE$         & $0.32\pm0.08\pm0.02\pm0.01$ & $-0.79\pm0.06\pm0.04\pm0.03$ \\
  $D^0\to\pi^-(\rho^+\to)K^+\overline{K}^0$ & $T_{PV}, E, PT, PE$         & $0.23\pm0.05\pm0.02\pm0.01$ & $-0.92\pm0.06\pm0.03\pm0.02$ \\

  $D^0\to\pi^0(\rho^0\to)\pi^+\pi^-$ & $C_{PV}, C_{VP}, E, PT, PC, PE$ & $0.14\pm0.04\pm0.05\pm0.01$ & $-0.61\pm0.05\pm0.04\pm0.02$ \\
  $D^0\to\pi^0(\rho^0\to)K^+K^-$ & $C_{PV}, C_{VP}, E, PT, PC, PE$ & $0.18\pm0.05\pm0.01\pm0.01$ & $-0.81\pm0.05\pm0.07\pm0.04$ \\
  $D^0\to\pi^0(\rho^0\to)K^0\overline{K}^0$ & $C_{PV}, C_{VP}, E, PT, PC, PE$ & $0.18\pm0.05\pm0.01\pm0.01$ & $-0.82\pm0.05\pm0.07\pm0.04$ \\

  $D^0\to\pi^0(\omega\to)K^+K^-$ &  $C_{PV}, C_{VP}, E, PT, PC, PE$ & $0.27\pm0.25\pm0.12\pm0.12$ & $11.28\pm1.32\pm0.54\pm0.03$ \\
  $D^0\to\pi^0(\omega\to)K^0\overline{K}^0$ &  $C_{PV}, C_{VP}, E, PT, PC, PE$ & $0.28\pm0.25\pm0.12\pm0.12$ & $11.26\pm1.32\pm0.53\pm0.03$ \\

  $D^0\to\pi^0(\phi\to)K^+K^-$ & $C_{PV}, PC$                        & $-0.43\pm0.08\pm0.00\pm0.00$ & $-4.72\pm0.37\pm0.00\pm0.00$ \\
  $D^0\to\pi^0(\phi\to)K^0\overline{K}^0$ &  $C_{PV}, PC$                        & $-0.43\pm0.08\pm0.00\pm0.00$ & $-4.72\pm0.37\pm0.00\pm0.00$ \\

  $D^0\to\eta(\rho^0\to)\pi^+\pi^-$ &  $C_{PV}, C_{VP}, E, PT, PC, PE$  & $10.15\pm1.29\pm0.90\pm0.28$ & $ 10.69\pm1.49\pm0.83\pm0.26$ \\
  $D^0\to\eta(\rho^0\to)K^+K^-$ &  $C_{PV}, C_{VP}, E, PT, PC, PE$  & $10.73\pm1.59\pm0.23\pm0.08$ & $ 11.16\pm1.81\pm0.03\pm0.02$ \\
  $D^0\to\eta(\rho^0\to)K^0\overline{K}^0 $ &  $C_{PV}, C_{VP}, E, PT, PC, PE$  & $10.73\pm1.59\pm0.22\pm0.07$ & $ 11.16\pm1.81\pm0.03\pm0.02$ \\

  $D^0\to\eta(\omega\to)K^+K^-$ &  $C_{PV}, C_{VP}, E, PT, PC, PE$  & $-1.53\pm0.27\pm0.03\pm0.01$ & $ 1.62\pm0.23\pm0.30\pm0.10$ \\
  $D^0\to\eta(\omega\to)K^0\overline{K}^0$ &  $C_{PV}, C_{VP}, E, PT, PC, PE$  & $-1.53\pm0.27\pm0.03\pm0.01$ & $ 1.62\pm0.23\pm0.30\pm0.10$ \\

  $D^0\to\eta(\phi\to)K^+K^-$ &  $C_{PV}, E, PC, PE$               & $-0.39\pm0.05\pm0.09\pm0.07$ & $2.47\pm0.66\pm0.60\pm0.43$ \\
  $D^0\to\eta(\phi\to)K^0\overline{K}^0$ &  $C_{PV}, E, PC, PE$               & $-0.39\pm0.05\pm0.09\pm0.07$ & $2.46\pm0.66\pm0.60\pm0.43$ \\

  $D^0\to\eta'(\rho^0\to)\pi^+\pi^-$ &  $C_{PV}, C_{VP}, E, PT, PC, PE$  & $-0.25\pm0.34\pm0.02\pm0.05$ & $2.74\pm0.63\pm0.36\pm0.11$ \\

  $D^0\to K^+(K^{*-}\to)\pi^0K^-$ & $T_{VP}, E, PT, PE$         & $0.65\pm0.10\pm0.07\pm0.06$ & $ 0.26\pm0.12\pm0.07\pm0.06$ \\

  $D^0\to K^-(K^{*+}\to)\pi^0K^+$ &  $T_{PV}, E, PT, PE$      & $-0.22\pm0.08\pm0.03\pm0.02$ & $1.47\pm0.12\pm0.00\pm0.00$ \\

  $D^0\to K^0(\overline{K}^{* 0}\to)\pi^+K^-$    & $E, PE$           & $-10.73\pm1.58\pm0\pm0.00$ & $-10.73\pm1.58\pm0\pm0.00$ \\

  $D^0\to\overline{K}^0(K^{*0}\to)\pi^-K^+$   & $E, PE$            & $-10.73\pm1.58\pm0\pm0.00$ & $ -10.73\pm1.58\pm0\pm0.00$ \\

  \hline\hline
 \end{tabular}
}
\end{table}

 \begin{table}[tbhp]
\caption{Same as Table \ref{CP_penguinD0}  for $D_{(s)}^+ \to P_1(V\to)P_2P_3$  in units of $10^{-4}$.}

 \label{CP_penguinDs+} 
 \vspace{0.2cm} 
\scalebox{0.88}{
\centering
\begin{tabular}{cccc}\hline\hline
Modes & Amplitudes & $A_{CP}$ & $A_{CP}^\mathrm{+cm, ql}$\\ 
\hline
  $D^+\to\pi^+(\rho^0\to)\pi^+\pi^-$ & $T_{VP}, C_{PV}, A, PT, PC$         & $-15.91\pm1.13\pm4.03\pm1.42$ & $-12.57\pm1.00\pm5.57\pm1.97$ \\
  $D^+\to\pi^+(\rho^0\to)K^+K^-$ & $T_{VP}, C_{PV}, A, PT, PC$         & $-10.77\pm0.63\pm3.02\pm1.07$ & $-12.65\pm0.66\pm2.12\pm0.75$ \\
  $D^+\to\pi^+(\rho^0\to)K^0\overline{K}^0$ & $T_{VP}, C_{PV}, A, PT, PC$         & $-10.58\pm0.62\pm2.99\pm1.07$ & $-12.51\pm0.65\pm2.14\pm0.76$ \\

  $D^+\to\pi^+(\omega\to)K^+K^-$ & $T_{VP}, C_{PV}, A, PT, PC$       & $6.00\pm0.76\pm1.01\pm0.34$ & $ 13.76\pm3.82\pm7.55\pm2.63$ \\
  $D^+\to\pi^+(\omega\to)K^0\overline{K}^0$ & $T_{VP}, C_{PV}, A, PT, PC$       & $5.92\pm0.76\pm1.05\pm0.35$ & $14.20\pm3.71\pm7.00\pm2.45$ \\

  $D^+\to\pi^+(\phi\to)K^+K^-$ & $C_{PV}, PC$                        & $-0.42\pm0.08\pm0.00\pm0.00$ & $-4.65\pm0.36\pm0.00\pm0.00$ \\
  $D^+\to\pi^+(\phi\to)K^0\overline{K}^0$ &  $C_{PV}, PC$                        & $-0.42\pm0.08\pm0.00\pm0.00$ & $-4.65\pm0.36\pm0.00\pm0.00$ \\

  $D^+\to\pi^0(\rho^+\to)\pi^+\pi^0$ & $T_{PV}, C_{VP}, A, PT, PC$         & $-1.45\pm0.38\pm0.60\pm0.21$ & $-3.91\pm0.35\pm0.85\pm0.30$ \\
  $D^+\to\pi^0(\rho^+\to)K^+\overline{K}^0$ & $T_{PV}, C_{VP}, A, PT, PC$         & $-0.53\pm0.15\pm0.16\pm0.06$ & $-2.44\pm0.18\pm0.29\pm0.10$ \\

  $D^+\to\eta(\rho^+\to)\pi^+\pi^0$ & $T_{PV}, C_{VP}, A, PT, PC$        & $36.57\pm9.58\pm24.74\pm8.20$ & $ 38.21\pm11.26\pm21.99\pm7.23$ \\
  $D^+\to\eta(\rho^+\to)K^+\overline{K}^0$ & $T_{PV}, C_{VP}, A, PT, PC$        & $31.10\pm9.36\pm22.16\pm7.79$ & $27.82\pm8.16\pm23.39\pm8.16$ \\

  $D^+\to\eta'(\rho^+\to)\pi^+\pi^0$ & $T_{PV}, C_{VP}, A, PT, PC$        & $-0.39\pm0.12\pm0.06\pm0.02$ & $2.73\pm0.35\pm0.32\pm0.11$ \\

  $D^+\to K^+(\overline{K}^{* 0}\to)\pi^+K^-$ & $T_{VP}, A, PT$       & $2.49\pm0.45\pm0.35\pm0.30$ & $ 2.12\pm0.46\pm0.34\pm0.30$ \\

  $D^+\to\overline{K}^0( K^{*+}\to)\pi^0K^+$ &  $T_{VP}, A, PT$       & $0.79\pm0.15\pm0.10\pm0.07$ & $ 2.38\pm0.16\pm0.12\pm0.08$ \\
 $D_s^+\to\pi^+(K^{*0}\to)\pi^-K^+$ & $T_{VP}, A, PT$              & $-2.19\pm0.44\pm0.27\pm0.23$ & $-1.72\pm0.46\pm0.27\pm0.23$ \\

  $D_s^+\to\pi^0(K^{*+}\to)\pi^0K^+$ & $C_{VP}, A, PT, PC$      & $-5.84\pm0.56\pm0.53\pm0.46$ & $-5.17\pm0.60\pm0.53\pm0.46$ \\

  $D_s^+\to\eta(K^{*+}\to)\pi^0K^+$ & $T_{PV}, C_{VP}, A, PT, PC$         & $-1.55\pm0.23\pm0.60\pm0.22$ & $ 0.18\pm0.49\pm0.65\pm0.23$ \\

  $D_s^+\to\eta'(K^{*+}\to)\pi^0K^+$ & $T_{PV}, C_{VP}, A, PT, PC$     & $-0.57\pm0.21\pm0.15\pm0.06$ & $-1.42\pm0.25\pm0.46\pm0.17$ \\

  $D_s^+\to K^+(\rho^0\to)\pi^+\pi^-$ & $C_{PV}, A, PT, PC$          & $0.67\pm0.08\pm0.16\pm0.12$ & $-0.77\pm0.12\pm0.18\pm0.13$ \\
  $D_s^+\to K^+(\rho^0\to)K^+K^-$ & $C_{PV}, A, PT, PC$          & $0.25\pm0.07\pm0.12\pm0.09$ & $-1.24\pm0.12\pm0.13\pm0.09$ \\
  $D_s^+\to K^+(\rho^0\to)K^0\overline{K}^0$ & $C_{PV}, A, PT, PC$          & $0.24\pm0.07\pm0.12\pm0.08$ & $-1.25\pm0.13\pm0.66\pm0.09$ \\

  $D_s^+\to K^+(\omega\to)K^+K^-$ & $C_{PV}, A, PT, PC$          & $-0.67\pm0.12\pm0.17\pm0.12$ & $6.77\pm0.35\pm0.17\pm0.12$ \\
  $D_s^+\to K^+(\omega\to)K^0\overline{K}^0$ & $C_{PV}, A, PT, PC$          & $-0.66\pm0.12\pm0.17\pm0.12$ & $6.78\pm0.35\pm0.17\pm0.12$ \\

  $D_s^+\to K^+(\phi\to)K^+K^-$ & $T_{VP}, C_{PV}, A, PT, PC$           & $2.87\pm0.44\pm1.18\pm0.41$ & $ 13.24\pm1.54\pm0.29\pm0.30$ \\
  $D_s^+\to K^+(\phi\to)K^0\overline{K}^0$ & $T_{VP}, C_{PV}, A, PT, PC$           & $2.87\pm0.43\pm1.18\pm0.40$ & $13.16\pm1.53\pm0.29\pm0.29$ \\

  $D_s^+\to K^0(\rho^+\to)\pi^+\pi^0$ & $T_{PV}, A, PT$                & $1.00\pm0.07\pm0.11\pm0.08$ & $ -0.11\pm0.10\pm0.11\pm0.07$ \\
  $D_s^+\to K^0(\rho^+\to)K^+\overline{K}^0$ & $T_{PV}, A, PT$                & $0.72\pm0.06\pm0.08\pm0.05$ & $ -0.38\pm0.08\pm0.07\pm0.05$ \\

  \hline\hline
 \end{tabular}
}
\end{table}

The SCS decays, on the other hand, also receive penguin 
contributions, which generate {\it CP} asymmetries through
tree-penguin interference. As shown in Tables~\ref{CP_penguinD0} 
and~\ref{CP_penguinDs+}, once penguin contributions are 
incorporated, the modes whose tree-level {\it CP} asymmetries 
are collected in Table~\ref{CP_tree} change only slightly in 
$A_{CP}$ values given in the third column. For example, 
the asymmetry of $D^0\to\eta(\rho^0\to)\pi^+\pi^-$ induced 
by tree-penguin interference is $1.01 \times 10^{-3}$, very 
close to $1.02 \times 10^{-3}$ obtained from tree  level 
interference alone. This indicates that the interference 
between the tree and penguin amplitudes is subdominant 
compared with the interference among the tree-level 
amplitudes themselves, owing to the strong suppression 
of the penguin contribution relative to the tree contribution. 
Modes lacking tree-level {\it CP} violation exhibit asymmetries
 mostly at the order $10^{-5}$. 

The inclusion of the cm and ql corrections, however, changes 
this picture qualitatively. Not only does the size of the asymmetries
change, but many of them also change sign.
Representative examples are
$D^0\to\pi^+\rho^-\to\pi^+\pi^-\pi^0$, whose asymmetry 
moves from $-0.36 \times 10^{-4}$ to $0.02\times 10^{-4}$, 
and $D^0\to\eta(\phi\to)K^+K^-$, 
which moves from $-0.39 \times 10^{-4}$ to $2.47\times 10^{-4}$. 
In the $D^+_{(s)}$ sector 
the most pronounced reversals occur in the
$D_s^+\to K^+(\rho^0\to)$ and $D_s^+\to K^+(\omega\to)$ channels, 
where the asymmetries (in units of $10^{-4}$) change from $0.67$, $0.25$, and $0.24$
to $-0.77$, $-1.24$ and $-1.25$, and from $-0.67$, $-0.66$ to 
$6.77$, $6.78$, respectively. 
This is because
the quark-loop integral in Eq. (\ref{qurkloopCq}) generates
a large imaginary part in the limit $m_q^2 \ll \langle l^2 \rangle$, 
and the resulting shift in the strong phases of the penguin amplitudes
is sizable.
By contrast, the two $E$-only channels $D^0\to K^0(\bar K^{*0}\to)\pi^+K^-$ 
and $D^0\to\bar K^0(K^{*0}\to)\pi^-K^+$ are left exactly unchanged 
by these corrections, both remaining at $-1.073 \times 10^{-3}$, consistent with the 
fact that the corrections enter only through the penguin Wilson coefficients 
while the amplitude of these two channels receive contributions from
$E$ and $PE$ alone, so that the correction cancels in the ratio that defines
$A_{CP}$. 

Experimentally, LHCb and BaBar have searched for {\it CP} asymmetries 
in $D^+ \to K^+ K^- \pi^+$~\cite{LHCb:2011nqf,BaBar:2012ize,LHCb:2024rkp},
and subsequent studies have extended the search to 
$D_{(s)}^+ \to K^- K^+ K^+$~\cite{LHCb:2023qne}.
No evidence for {\it CP} asymmetry has been established in 
these modes so far, owing to the limited data samples. 
Among the modes listed in Tables~\ref{CP_penguinD0} and~\ref{CP_penguinDs+},
the two with the largest asymmetries are  
$3.657 \times 10^{-3}$ and $3.110  \times 10^{-3}$ respectively,
which become $3.821 \times 10^{-3}$ and $2.782 \times 10^{-3}$ 
after the cm and ql corrections are included. 
The remaining candidates, with asymmetries at the 
$10^{-4}-10^{-3}$ level, such as 
  $D^0 \to \pi^0 (\omega \to ) K^+ K^-$,
 $D^0 \to \pi^0 (\phi \to ) K^+ K^-$,
 $D^0 \to K^0 (\bar K^{*0} \to ) \pi^+ K^-$, and
 $D^0 \to \bar K^0 (K^{*0} \to ) \pi^- K^+$,
 remain to be tested by future experimental measurements.
 

\subsection{Local {\it CP} asymmetries in three-body $D \to P_1 (V\to) P_2 P_3$ decays}
\label{LocCP}
A single resonance rarely produces an integrated {\it CP} asymmetry 
large enough to be of practical interest. What makes the three-body
decays useful is a different effect,
e.g. two or more resonances of comparable mass
populate the same region of phase space, and
the invariant mass $s$ dependence of the
Breit-Wigner propagators supplies a relative phase 
that varies across the Dalitz plot.
The local asymmetry therefore changes in magnitude and in sign
from one corner of the plot to another, and a two-dimensional analysis is far more
sensitive than an integrated measurement. 
The four classes of decay below illustrate this mechanism.

\paragraph*{$\mathrm{(i)}$ \textbf{$D^+ \to K^+ K^- \pi^+$}}

The $D^+ \to K^+ K^- \pi^+$ mode, studied in Dalitz plot analyses 
by LHCb~\cite{LHCb:2011nqf}, BaBar~\cite{BaBar:2012ize}, 
and CLEO~\cite{CLEO:2008msk}, is dominated by the $\phi$, 
$\bar K^{*0}(892)$ and $\bar K^{*0}(1430)$ resonances,
with fit fractions about $28 \% $, $26 \% $ and $19 \% $,
respectively. In Table~\ref{CP_penguinDs+}, we obtain
$A_{CP}^\mathrm{+cm,ql} (D^+ \to \pi^+(\phi \to ) K^+ K^-)=-4.65 \times 10^{-4}$
and $A_{CP}^\mathrm{+cm,ql} (D^+ \to K^+(\bar K^{*0}(892) \to ) K^- \pi^+)=2.12 \times 10^{-4}$.
Knowledge of the $\bar K^{*0}(1430)$ resonance is too limited to
fix its contribution,  so we retain
only the $\phi$ and $\bar K^{*0}(892)$ and examine their interference. 
The two integrated asymmetries carry opposite signs, 
yet this does not imply cancellation locally, as
the $\phi$ is narrow while the $\bar K^{*0}$ is broad, 
and the phase between them runs with $s$.

\begin{figure}
    \centering
    $A_{CP}\ (\times 10^{-4})$\\[2pt]
    \includegraphics[height=6cm]{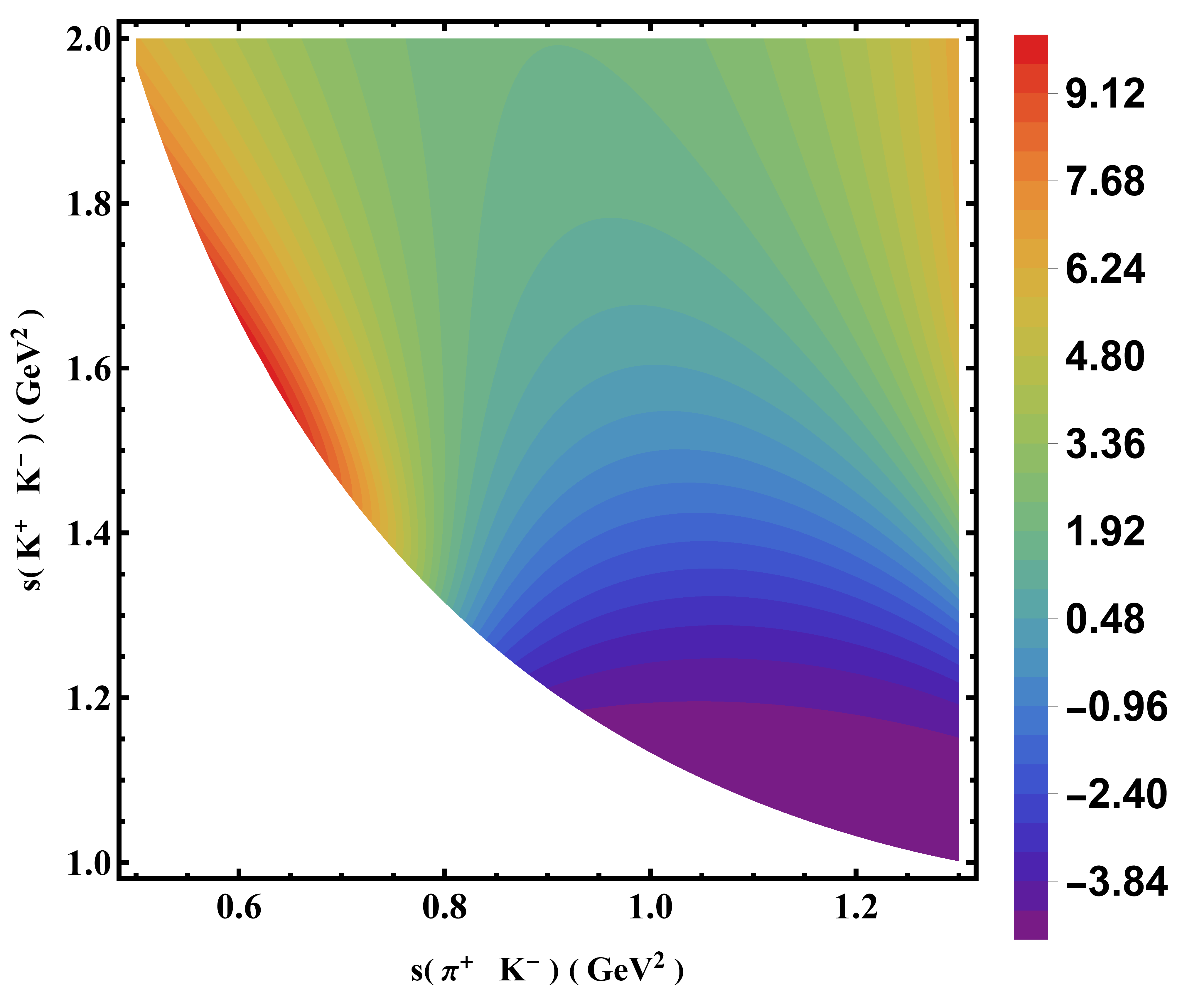}
    \hspace{0.5cm}
    \caption{ {\it CP} asymmetry distribution of $D^+ \to  K^+ K^- \pi^+$ 
    induced by the interference between the $\phi$ and $\bar K^{*0}$ 
    resonances, in units of $10^{-4}$, in the 
    $s_{K^- \pi^+}$-$s_{K^+ K^-}$ plane.}
    \label{fig:cp_Local1} 
\end{figure}

The amplitude is written as
\begin{align}
\mathcal{A}(D^+ \to K^+ K^- \pi^+) \approx \mathcal{A}_{\bar K^{*0}}\, +\, \mathcal{A}_\phi\, , 
\end{align}
with 
\begin{align}
\begin{aligned}
\mathcal{A}_{\bar K^{*0}} &\equiv \mathcal{A}(D^+ \to K^+(\bar K^{*0} \to ) K^- \pi^+) \, ,\\
\mathcal{A}_{\phi} &\equiv \mathcal{A}(D^+ \to \pi^+(\phi \to ) K^+ K^-)\, .
\end{aligned}
\end{align}
No additional phase between the two amplitudes is introduced, 
since no experimental information on such a phase is available.
These amplitudes interfere, so that the local  {\it CP} asymmetry
of $D^+ \to K^+ K^- \pi^+$ varies from region to region.
With $\mathcal{A}_{\bar K^{*0}}$ and $\mathcal{A}_{\phi}$ calculated 
from Eqs.(\ref{eq:T})-(\ref{eq:A}) and Eqs.(\ref{eq:PT})-(\ref{eq:PE}),
the Dalitz plot distribution of the {\it CP} asymmetry for $D^+ \to K^+ K^- \pi^+$
is shown in Fig.~\ref{fig:cp_Local1}, with the invariant masses 
$s(\pi^+K^-)$ and $s(K^+K^-)$ taken as $x-$ and $y-$ coordinate, 
respectively. 
Although the integrated asymmetry of each resonance listed in 
Table~\ref{CP_penguinDs+} is of order $\mathcal{O} (10^{-4})$,
the local  {\it CP} asymmetry reaches  to the order $1 \times 10^{-3}$
 in the region around $(s_{\pi^+ K^-},s_{K^+ K^-})=(0.62,1.61)$ 
 owning to the interference between
$D^+ \to K^+(\bar K^{*0} \to ) K^- \pi^+$ and $D^+ \to \pi^+(\phi \to ) K^+ K^-$
modes.

\paragraph*{$\mathrm{(ii)}$ \textbf{$D^+ \to K^+  \bar K^0  \pi^0$}}

\begin{figure}
    \centering
    $A_{CP}\ (\times 10^{-4})$\\[2pt]
    \includegraphics[height=6cm]{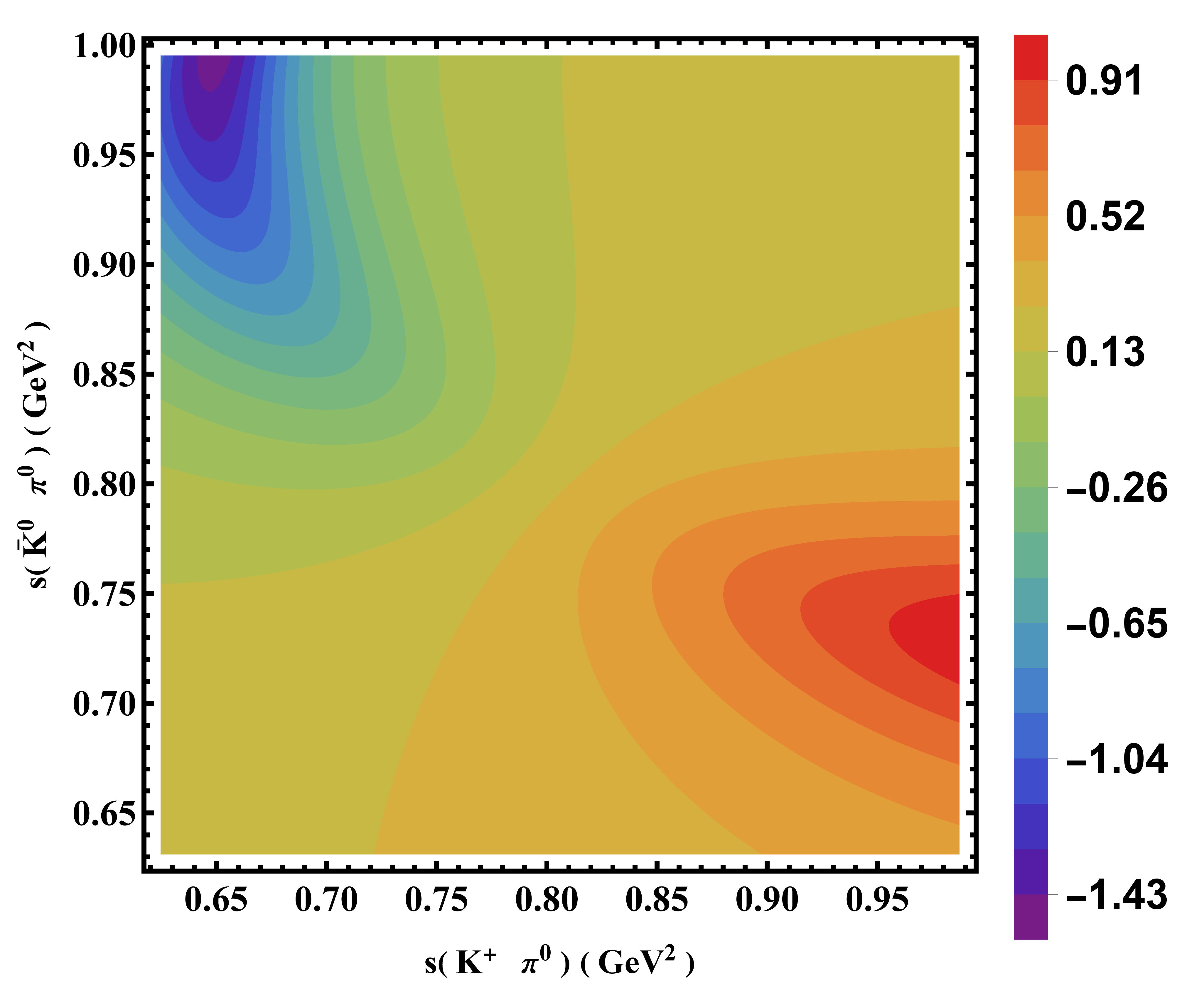}
    \hspace{0.5cm}
    \caption{{\it CP} asymmetry distribution of $D^+ \to K^+  \bar K^0  \pi^0$
    with $K^{*+}$ and $\bar K^{*0}$ resonances, in units of $10^{-4}$, in the 
    $s_{K^+ \pi^0}$-$s_{\bar K^0 \pi^0}$ plane.}
    \label{fig:cp_Local2} 
\end{figure}

The mode $D^+ \to K^+  \bar K^0  \pi^0$ 
poses the opposite situation. Its amplitude
analysis, recently completed by BESIII~\cite{BESIII:2021dmo}, assigns fit fractions of
about $57\%$ to $K^{*+}$ and $10\%$ to $\bar K^{*0}$, e.g. 
one resonance supplies most of the
rate while the other contributes a small admixture. 
Such an imbalance would suggest that
the local asymmetry simply follows the dominant resonance, 
and the Dalitz plot shows that it does not. 
Writing
\begin{align}
\mathcal{A}(D^+ \to K^+\bar{K}^0 \pi^0) \approx \mathcal{A}_{K^{*+}}+ \mathcal{A}_{\bar{K}^{*0}}\, ,
\end{align}
with 
\begin{align}
\begin{aligned}
\mathcal{A}_{K^{*+}} &\equiv \mathcal{A}(D^+ \to \bar K^0 (K^{*+} \to ) K^+ \pi^0) \, ,\\
\mathcal{A}_{\bar K^{*0}} &\equiv \mathcal{A}(D^+ \to  K^+ (\bar K^{*0} \to ) \bar K^0 \pi^0) \, .
\end{aligned}
\end{align}
We show the resulting distribution in Fig.~\ref{fig:cp_Local2}, 
taking $s_{K^+\pi^0}$ along $x$ and $s_{\bar K^0\pi^0}$ along $y$. 
Two extrema of comparable size but opposite sign
emerge in the plot,  $-1.5\times10^{-3}$ around 
$(s_{K^+\pi^0},s_{\bar K^0\pi^0})=(0.64,0.99)$ and
$1.0\times10^{-3}$ around $(0.99,0.71)$. 
For comparison, the two integrated values are
$A_{CP}(D^+ \to \bar K^0 (\bar K^{*+} \to ) K^+ \pi^0)=2.38 \times 10^{-4}$ and 
$ A_{CP}(D^+ \to  K^+ (\bar K^{*0} \to ) \bar K^0 \pi^0)=2.12 \times 10^{-4}$.
The $10\%$ component is thus not negligible for the local
structure, even though it is almost invisible in the rate.

\paragraph*{$\mathrm{(iii)}$ \textbf{$D^0 \to K^+ K^- \pi^0$}}

 \begin{figure}
    \centering
    $A_{CP}\ (\times 10^{-4})$\\[2pt]
    \includegraphics[height=6cm]{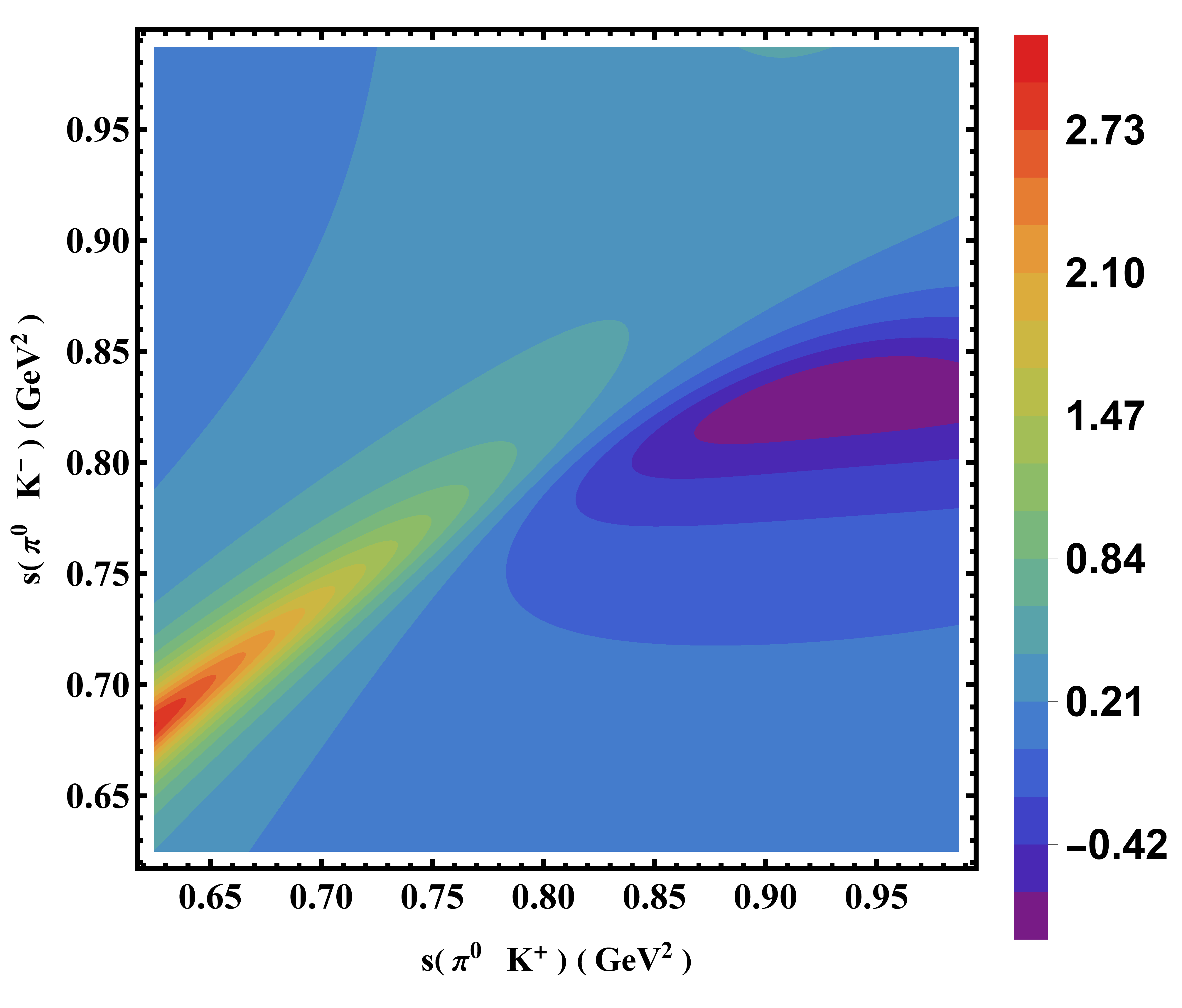}
    \hspace{0.5cm}
    \caption{ {\it CP} asymmetry distribution of $D^0 \to K^+ K^-\pi^0 $ 
    in units of $10^{-4}$, arising from the interference of the $K^{*+}$
    and $K^{*-}$ resonances. The plane is spanned by $s_{ \pi^0 K^+}$
    and $s_{\pi^0 K^- }$.}
    \label{fig:cp_Local3} 
\end{figure}
The neutral  mode $D^0 \to K^+ K^- \pi^0$ differs from the previous 
two. Its two resonances, $K^{*+}$ and $K^{*-}$, are a
charge-conjugate pair.
This mode was analyzed in the FAT 
approach with previously fitted parameters~\cite{Zhou:2018suj}.
In the present analysis the updated  parameters are adopted.
The decay amplitude reads
\begin{align}
\begin{aligned}
\mathcal{A}(D^0 \to K^+K^- \pi^0) &\approx \mathcal{A}_{K^{*+}}\, +\, \mathcal{A}_{K^{*-}}\, ,
\end{aligned}
\end{align}
where
\begin{align}
\begin{aligned}
\mathcal{A}_{K^{*+}} &\equiv \mathcal{A}(D^0 \to K^- (K^{*+} \to ) K^+ \pi^0) \, ,\\
\mathcal{A}_{ K^{*-}} &\equiv \mathcal{A}(D^+ \to  K^+ (K^{*-}\to ) K^- \pi^0) \, .
\end{aligned}
\end{align}
The Dalitz plot distribution of the {\it CP} asymmetry for 
$D^0 \to K^+ K^- \pi^0$ is shown in Fig.~\ref{fig:cp_Local3}, with
$s(\pi^0 K^+)$ versus $s(\pi^0 K^-)$.
Although the integrated asymmetries of the two resonances listed in 
Table~\ref{CP_penguinD0} are only
$A_{CP}(D^0 \to K^- (K^{*+} \to ) K^+ \pi^0) = 1.47 \times 10^{-4} $ and
$A_{CP}(D^0 \to K^+ (K^{*-} \to ) K^- \pi^0) = 0.26 \times 10^{-4} $, respectively,
the local  {\it CP} asymmetry can reach $-0.8  \times 10^{-3}$
 in the vicinity of $(s_{\pi^0 K^+},s_{\pi^0 K^-})=(0.94,0.83)$ and 
up to $3  \times 10^{-3}$ around $(s_{\pi^0 K^+},s_{\pi^0 K^-})=(0.62,0.68)$
 owning to the interference between the two  $K^{*+}$, $K^{*-}$ resonances.
 
 \paragraph*{$\mathrm{(iv)}$ \textbf{$D^0 \to \pi^+ \pi^- \pi^0$}}
  \begin{figure}
    \centering
    $A_{CP}\ (\times 10^{-3})$\\[2pt]
    \includegraphics[height=6cm]{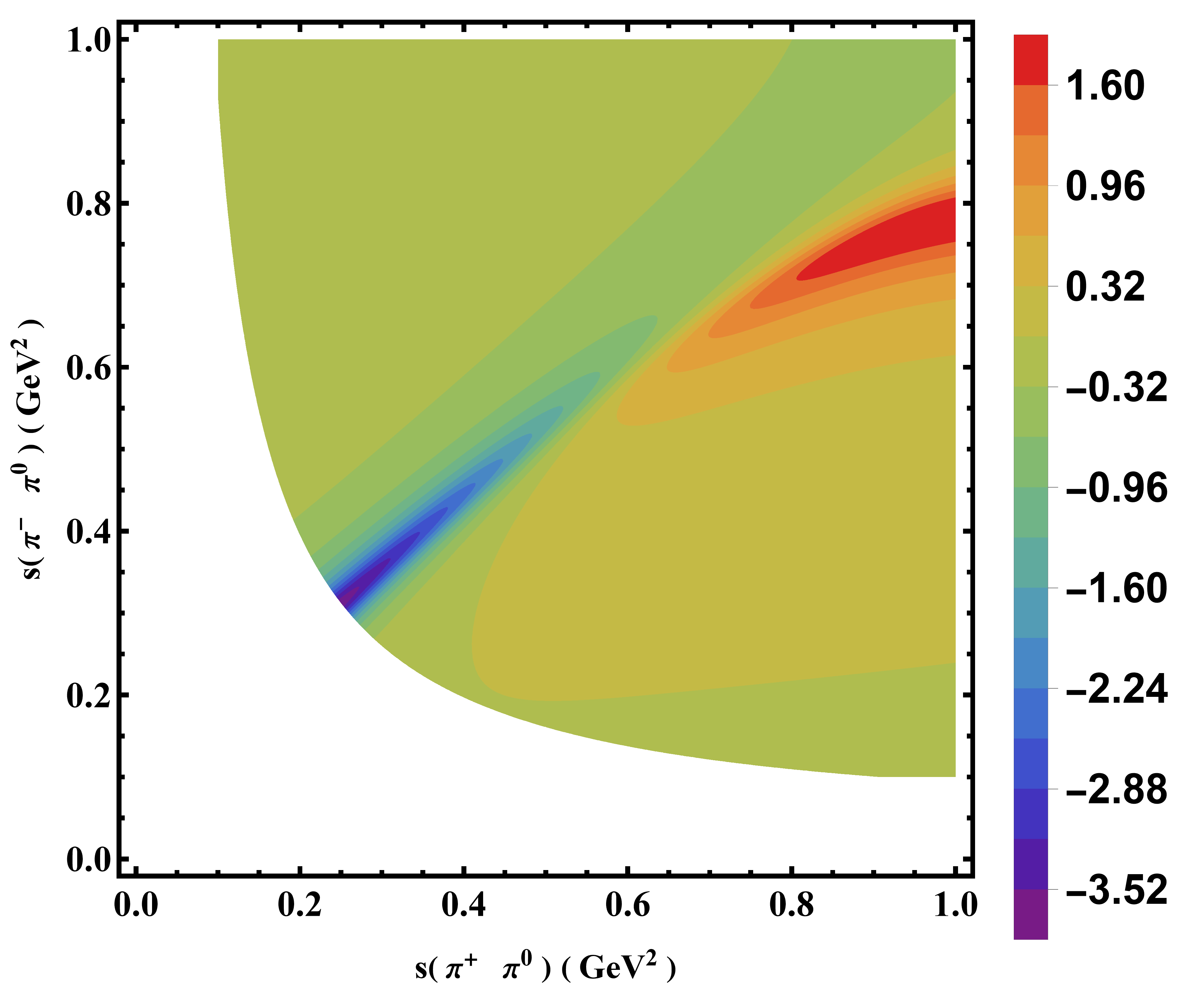}
    \hspace{0.5cm}
    \includegraphics[height=6cm]{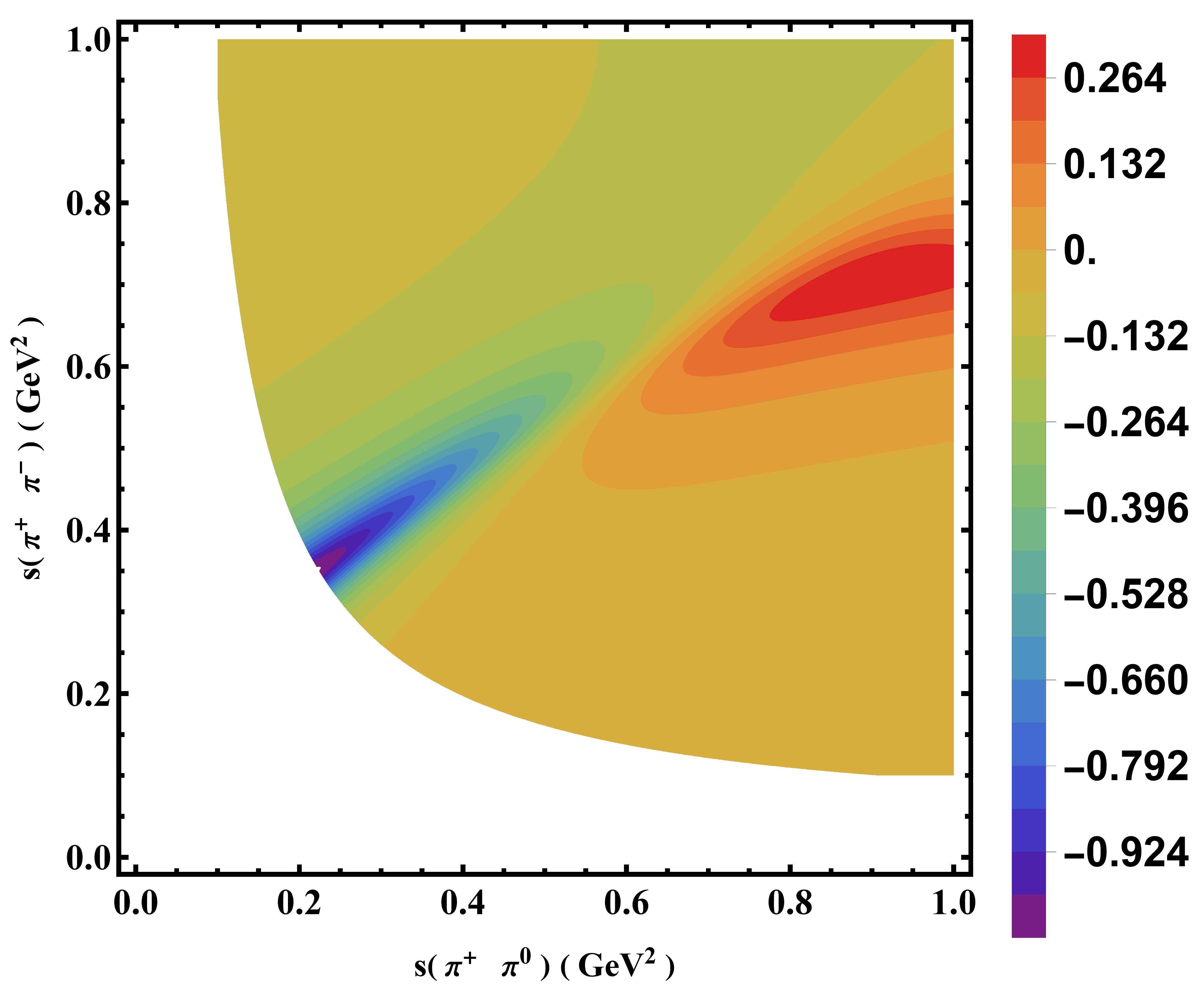}
    \caption{{\it CP} asymmetry distribution of $D^0 \to \pi^+\pi^- \pi^0$
    induced by the interference of $\rho(770)^{\pm}$ and $\rho(770)^0$ 
    resonances, in units of $10^{-3}$, with the 
    $s_{\pi^+ \pi^0}$ versus $s_{\pi^- \pi^0} $ ($s_{\pi^+ \pi^-}$) plane
    in the left (right) panel.}
    \label{fig:cp_Local4}
\end{figure}

The final example, $D^0 \to \pi^+ \pi^- \pi^0$, has also been measured by BaBar~\cite{BaBar:2007dro}
 through a Dalitz analysis, with fit fractions of $(68.1 \pm 0.6)\%$, $(34.6 \pm 0.8)\%$
 and $(25.9 \pm 1.1)\%$ for $\rho(770)^+ \pi^-$, $\rho(770)^- \pi^+$ and 
 $\rho(770)^0 \pi^0$, respectively. 
Each two-body asymmetry is very small, of order $\mathcal{O} (10^{-5})$ in Table~\ref{directCP},
 which raises the question of whether the Dalitz distributions of 
 $A_{CP}(D^0 \to \pi^+ \pi^- \pi^0)$ in the region where
  $\rho(770)^\pm$ and $\rho(770)^0 $ overlap can still produce 
 a visible local effect.
With
\begin{align}
\mathcal{A}(D^0 \to \pi^+\pi^-\pi^0) \approx \mathcal{A}_{\rho^+}+ \mathcal{A}_{\rho^-}+ \mathcal{A}_{\rho^0}\, ,
\end{align}
where  $ \mathcal{A}_{\rho^+}, \mathcal{A}_{\rho^-}, \mathcal{A}_{\rho^0}$ denote the amplitudes
of $D^0 \to \pi^- (\rho^+ \to) \pi^+ \pi^0$, $D^0 \to \pi^+ (\rho^- \to)  \pi^- \pi^0$, 
and $D^0 \to \pi^0 (\rho^0 \to) \pi^+ \pi^-$.

The Dalitz plot distribution of the {\it CP} asymmetry for $D^0 \to \pi^+ \pi^- \pi^0$
is shown in Fig.~\ref{fig:cp_Local4},
with $s_{\pi^+ \pi^0}$ against $s_{\pi^- \pi^0} $ ($s_{\pi^+ \pi^-}$)
in the left (right) plot. 
 The local  {\it CP} asymmetry reaches $-4  \times 10^{-3}$
near $(s_{\pi^+ \pi^0},s_{\pi^0 K^-})=(0.23,0.29)$ and 
 around to $2 \times 10^{-3}$ at $((s_{\pi^+ \pi^0},s_{\pi^0 K^-})=(0.98,0.77)$ 
 in the left plot in Fig.~\ref{fig:cp_Local4}.
the right plot exhibits the same structure under the other pairing. 
 The contrast with the $10^{-5}$ level of the individual two-body asymmetries 
 is the largest in the four classes considered here.


 \section{Conclusion}\label{sec:4}
 We have calculated the {\it CP} asymmetries of the quasi-two-body decays
$D \to P_1(V\to)P_2P_3$ in the FAT framework, with the nonfactorizable
parameters of the topological amplitudes extracted from data and the resonant
dynamics described by relativistic Breit-Wigner line shapes. The decays fall into
four classes according to the vector resonance ($\rho, K^*, \phi $, $\omega$),
the first three governed by pole dynamics and the fourth, $P_1(\omega\to)KK$, 
arising entirely from the Breit-Wigner tail. 
The predicted asymmetries lie at the $10^{-4}$--$10^{-3}$ level, within reach of
LHCb, Belle II and STCF.
 
Two results stand out. First, the chromomagnetic penguin and quark-loop
corrections, though they enter only through the penguin Wilson coefficients, are
far from a small perturbation, e.g. they can flip the sign of $A_{CP}$ in
Tables~\ref{CP_penguinD0} and~\ref{CP_penguinDs+} and amplify the $\phi$ and
$\omega$ modes by an order of magnitude, the effect being driven by the large
imaginary part that the quark-loop integral develops for
$m_q^2\ll\langle l^2\rangle$. 
Second, the local asymmetries on the Dalitz plot are
one to two orders of magnitude larger than the integrated ones, reaching
$-4\times10^{-3}$ in $D^0\to\pi^+\pi^-\pi^0$ and $3\times10^{-3}$ in
$D^0\to K^+K^-\pi^0$, even where the integrated values are as small as $10^{-5}$. 
The enhancement follows from the $s$ dependence of the Breit-Wigner
propagators, which supplies a relative phase varying across phase space wherever
two resonances of comparable mass overlap. A two-dimensional analysis is therefore
considerably more sensitive than an integrated measurement, and the required
Dalitz analyses are the same ones that yield the fit fractions.


\section*{Acknowledgments}
The work is supported by the National Natural Science Foundation of China
under Grant No.12465017.

\bibliographystyle{bibstyle}
\bibliography{refs}

\end{document}